%% file: 00_main.tex
\documentclass[a4paper,fleqn]{cas-dc}
\makeatletter
\renewcommand\printorcid{}
\makeatother

\shorttitle{}

\shortauthors{Jonghan Lim et~al.}

\usepackage[numbers]{natbib}
\usepackage{enumitem}
\usepackage[font=small,labelfont=bf]{caption}   
\usepackage{float}   
\usepackage{algorithm}
\usepackage[noend]{algpseudocode}
\usepackage{cleveref}
\usepackage{caption}
\usepackage{graphicx}
\usepackage{multirow}
\usepackage{array}

\usepackage{xcolor}
\newcommand{\jl}[1]{{\color{black}#1}}
\newcommand{\jltwo}[1]{{\color{black}#1}}

\usepackage{marginnote}
\usepackage{comment}
\usepackage{amsmath,booktabs,tabularx}

\newtheorem{defn}{Definition}
\AtBeginEnvironment{defn}{\setlength{\topsep}{0pt}\setlength{\partopsep}{0pt}}

\definecolor{rev1}{RGB}{236,0,140}   
\definecolor{jltwo}{RGB}{236,0,140}   
\definecolor{rev2}{RGB}{0,150,0}   

\newenvironment{revisioncolor}[2]{%
    \marginnote{\textcolor{#2}{\textbf{#1}}}[0pt]%
    \color{#2}%
}{%
    \color{black}%
}

\newcolumntype{M}[1]{>{\centering\arraybackslash}m{#1}} 

\usepackage[hyperfirst=false]{glossaries}

\newacronym{fsm}{FSM}{Finite State Machine}
\newacronym{kg}{KG}{Knowledge Graph}
\newacronym{hitl}{HITL}{Human-in-the-loop}

\newacronym{cps}{CPS}{Cyber Physical System}
\newacronym{cpps}{CPPS}{Cyber-Physical Production System}
\newacronym{des}{DES}{Discrete Event System}
\newacronym{fsa}{FSA}{Finite State Automata}
\newacronym{dfa}{DFA}{Deterministic Finite Automaton}
\newacronym{ltlf}{LTLf}{Linear Temporal Logic on Finite Traces}
\newacronym{ltl}{LTL}{Linear Temporal Logic}
\newacronym{llm}{LLM}{Large Language Model}
\newacronym{tl}{TL}{Temporal Logic}
\newacronym{nl}{NL}{Natural Language}

\newacronym{ol}{OL}{Outline-Level}
\newacronym{el}{EL}{Event-Level}

\newacronym{mas}{MAS}{Multi-Agent System}
\newacronym{mams}{MAMS}{Multi-Agent Manufacturing System}
\newacronym{pa}{PA}{Product Agent}
\newacronym{ra}{RA}{Resource Agent}
\newacronym{cca}{CCA}{Central Controller Agent}
\newacronym{dag}{DAG}{Directed Acyclic Graph}
\newacronym{dfs}{DFS}{Depth First Search}
\newacronym{cegis}{CEGIS}{Counterexample Guided Inductive Synthesis}

\makeatletter
\patchcmd{\@author}
  {\color{gray}}%
  {\color{black}}%
  {}{}
\makeatother

\def\tsc#1{\csdef{#1}{\textsc{\lowercase{#1}}\xspace}}
\tsc{WGM}
\tsc{QE}
\tsc{EP}
\tsc{PMS}
\tsc{BEC}
\tsc{DE}

\begin{document}
\let\WriteBookmarks\relax
\def\floatpagepagefraction{1}
\def\textpagefraction{.001}

\title [mode = title]{A Neuro-Symbolic Architecture for Safe and Feasible Self-Recovery in Multi-Agent Manufacturing Systems}

%

\author[1]{Jonghan Lim}
\cormark[1]
\ead{jxl567@psu.edu}

\author[2]{Shih-Jie Shih}
\ead{sfs6681@psu.edu}

\author[3]{Jiabao Zhao}
\ead{jpz5469@psu.edu}

\author[3]{Evan Watts}
\ead{eww5242@psu.edu}

\author[2]{Rômulo Meira-Góes}
\ead{romulo@psu.edu}

\author[1,3]{Ilya Kovalenko}
\ead{iqk5135@psu.edu}

\affiliation[1]{organization={Harold and Inge Marcus Department of Industrial and Manufacturing Engineering},
    addressline={Pennsylvania State University}, 
    city={University Park},
    postcode={16802}, 
    country={USA}}
\affiliation[2]{organization={School of Electrical Engineering and Computer Science},
    addressline={Pennsylvania State University}, 
    city={University Park},
    postcode={16802}, 
    country={USA}} 
\affiliation[3]{organization={Department of Mechanical Engineering},
    addressline={Pennsylvania State University}, 
    city={University Park},
    postcode={16802}, 
    country={USA}}

\cortext[cor1]{~Corresponding author}

\begin{abstract}
With the growing demand for individualized products, manufacturers face a wider range of product requirements and operating conditions on the shop floor. This variety makes disruptions more challenging to anticipate and limits the use of predefined recovery plans. Multi-agent manufacturing systems, where software agents coordinate production tasks, offer flexibility by reassigning work among available resources. However, their recovery plans remain bounded by the actions defined in the plant model, even when resources have the capabilities needed for recovery. To address these challenges, we propose a neuro-symbolic framework that expands recovery options beyond the predefined plant model. The framework uses a large language model to propose recovery actions and verifies their safety and feasibility through symbolic validation. Case studies involving four unexpected disruptions showed that resource capabilities can be used in new ways to restore a path to nominal production. The framework produced valid recovery sequences in 96\% of attempts, compared with 29\% without symbolic validation. We demonstrated that selected recovery sequences could be converted into executable programs that run successfully in a simulated manufacturing environment.
\end{abstract}


\begin{NoHyper}
\maketitle
\end{NoHyper}

\section{Introduction}
\label{sec:introduction}

\input{10_introduction.tex}
\section{Related Work}
\label{sec:relatedwork}

\input{20_relatedwork_v3.tex}

\section{Problem Formulation}
\label{sec:formulation}

\input{30_formulation.tex}

\section{Architecture}
\label{sec:architecture}

\input{40_architecture.tex}

\section{Recovery Coordination}
\label{sec:recovery}

\input{50_recovery.tex}

\section{Case Studies}
\label{sec:casestudy}

\input{60_casestudy.tex}

        
\section{Conclusion}
\label{sec:conclusion}

\input{70_conclusion.tex}


\section*{Declaration of generative AI and AI-assisted technologies in the writing process}

During the preparation of this work, the authors used ChatGPT in order to improve readability and language. All reported data and results are drawn from the experiments described in this study. After using this tool/service, the authors reviewed and edited the content as needed and take full responsibility for the content of the publication.
\section*{Acknowledgments}
This work was supported in part by the National Science Foundation under CAREER Award No.~2442362 \jltwo{and ECCS award No. 2446782}, and in part by the Pennsylvania Manufacturing Innovation Program.




\setlength{\bibsep}{0pt}

\end{document}

%% file: 10_introduction.tex
Customer demand for personalization is driving greater product variety in manufacturing~\cite{gu2024smart}. This variety expands the space of possible process configurations, resource assignments, and coordination decisions during production. To manage this complexity, manufacturers are increasingly investing in AI-assisted decision-making and smart factory infrastructures to improve productivity and flexibility~\cite{deloitte2026manufacturing, lee2026roadmap}. In manufacturing,~\glspl{cpps} support these efforts by linking shop-floor equipment to monitoring and control software so that production decisions can account for current operating conditions~\cite{monostori2016cyber}.

In the context of~\glspl{cpps},~\glspl{mas} enable products, resources, and coordination functions to operate as interacting agents~\cite{monostori2006agent,leitao2009agent}. By distributing decision-making across agents, \glspl{mas} enable decentralized and scalable control in dynamic production environments.
\jltwo{
Model-based agent architectures can improve flexibility and responsiveness over rule-based control architectures by enabling product-level decision-making and dynamic resource reallocation~\cite{kovalenko2019model,bi2024dynamic}.}
Recent developments in generative AI, particularly~\glspl{llm}, have created new opportunities to further improve the flexibility of \gls{mas}-based manufacturing control. 
\jltwo{
While model-based agents are limited to the behaviors encoded in their models, \gls{llm}-enabled agents can use their reasoning capabilities to handle situations that were not predefined. For example, they have been used to adaptively match new product requirements to resource capabilities and respond to manufacturing disruptions at runtime~\cite{lim2026adaptive,lim2025exploration}.
}

\jl{However, \gls{llm} outputs are not always reliable. Prior studies have reported problems include incorrect function calls and limited adaptability to dynamic production constraints~\cite{lim2024large,liu2026llm}.}
\jltwo{Therefore, adapting to dynamic changes on the shop floor requires both the flexibility in identifying new actions and reliability in execution. The first research challenge (RC) is identifying actions beyond predefined process models~\textit{(RC1)}.} An unexpected disruption, such as a part being dropped in an unexpected location or a resource becoming unavailable, can place the system in an undefined state. Existing replanning methods can search only within the modeled behavior space. They cannot consider transitions outside the model, even when available resources have the capabilities to restore the process. \glspl{llm} can expand this behavior space by proposing alternative actions at runtime. \jltwo{However, this added flexibility introduces uncertainty into manufacturing control, since an~\gls{llm} can propose actions that are invalid in the current system state, physically infeasible, or in violation of process or safety constraints. The lack of guarantees on these actions at runtime is another challenge~\textit{(RC2)}. Thus, model-based control cannot adapt beyond its predefined behavioral space, while adaptive decisions without verification increase the risk to operational reliability.}

\jltwo{One promising approach to addressing these challenges is neuro-symbolic AI, which combines data-driven learning with symbolic knowledge representations and logical reasoning~\cite{bhuyan2024neuro,garcez2023neurosymbolic}. Neural models can identify patterns in complex or unstructured data, while symbolic methods can logically represent domain knowledge and requirements.} This integration aims to leverage the learning capabilities of neural models while improving the safety and explainability of AI systems~\cite{garcez2023neurosymbolic}. 
One symbolic representation used in neuro-symbolic AI is \gls{tl}, which expresses ordering and safety requirements over sequences of events~\cite{pnueli1977temporal}. In robotics, neural-network planners and \glspl{llm} have been integrated with \gls{tl} specifications for motion and task planning applications~\cite{sun2024neurosymbolic,xu2025nl2hltl2plan}. \jltwo{In manufacturing control, \glspl{des} can provide a symbolic representation for modeling event-driven product and resource behavior~\cite{kovalenko2020priced,cassandras2007introduction, shih2026neurosymbolic}.}

Leveraging these symbolic representations, this study extends the \gls{llm}-enabled multi-agent manufacturing control architecture introduced in~\cite{lim2026logic} to support adaptive recovery with reliable execution. The previous architecture verified \gls{llm}-generated task allocations against encoded safety requirements using \gls{des} models. However, it was limited to plans composed of predefined resource behaviors. It did not support recovery when a disruption moved the manufacturing process outside its modeled behavior. The proposed framework addresses this limitation by combining \gls{llm}-enabled recovery generation with symbolic validation. As illustrated in \Cref{fig:recovery-space}, neural proposals expand the recovery space beyond predefined behaviors, while symbolic validation filters unsafe or infeasible candidates. The main contributions of this paper include:
(1) a neuro-symbolic \gls{mas} framework for recovering from disruptions outside predefined process behaviors,
(2) an \gls{llm}-based approach for identifying candidate recovery actions from the current system state and available resource capabilities, and
(3) a \gls{des}-based validation method for evaluating candidate actions and forming a valid recovery sequence before execution.

The remainder of this paper is organized as follows. Section~\ref{sec:relatedwork} reviews the related work. Section~\ref{sec:formulation} introduces the preliminaries and formulates the runtime recovery problem. Section~\ref{sec:architecture} presents the proposed neuro-symbolic multi-agent architecture for runtime recovery. Section~\ref{sec:recovery} describes how the agents coordinate to synthesize and validate recovery actions. Section~\ref{sec:casestudy} evaluates the proposed approach across multiple manufacturing failure scenarios.
Finally, Section~\ref{sec:conclusion} concludes the paper and outlines future research directions.

%% file: 20_relatedwork_v3.tex
\begin{figure}[pos=t]
\smallskip
\smallskip
    \captionsetup{belowskip=-1pt}
    \includegraphics[width=.48\textwidth]{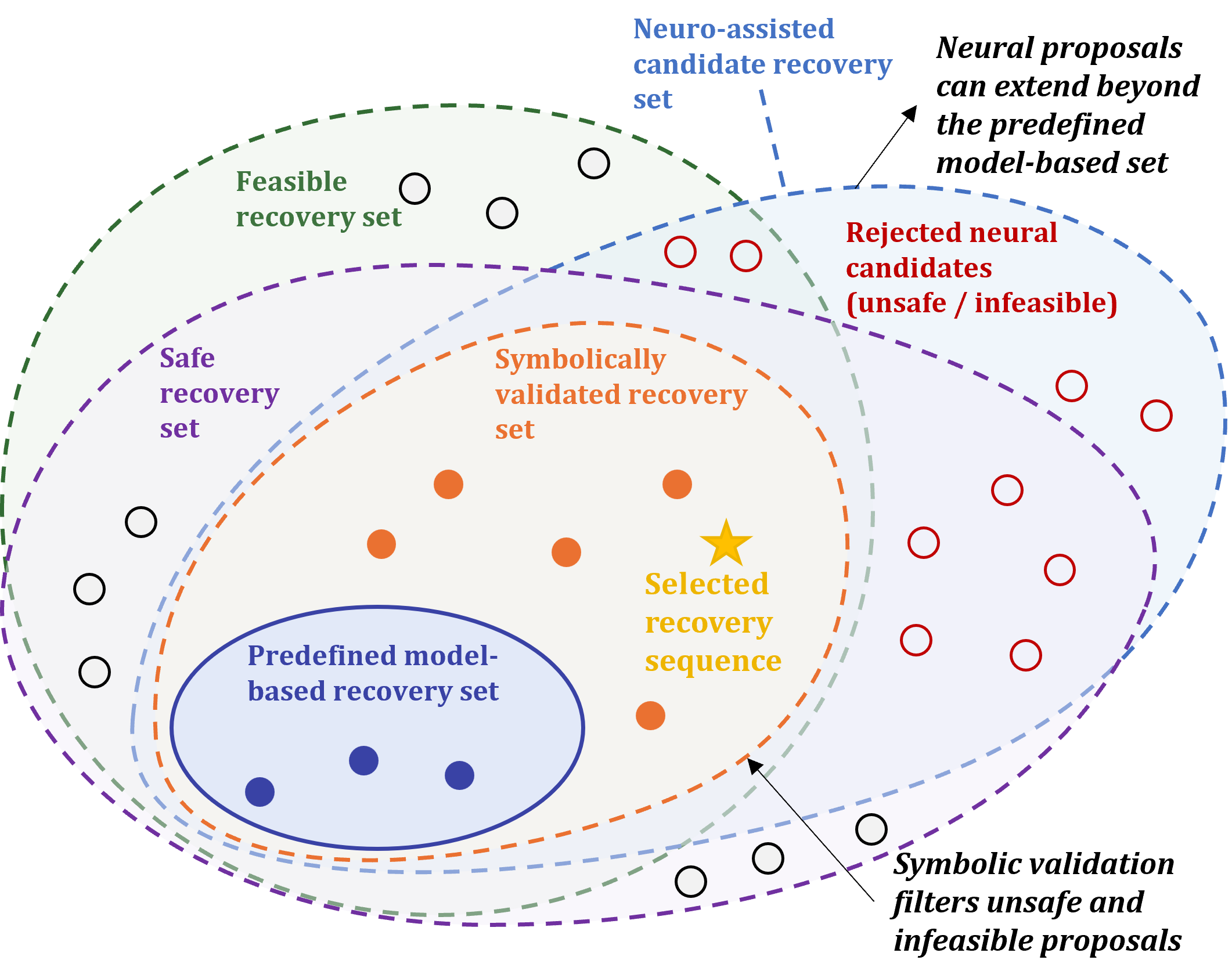}
    \caption{Illustration of the neuro-symbolic recovery approach. Neural proposals expand the available recovery actions beyond predefined model-based behaviors, while symbolic validation and physical-feasibility checks filter unsafe or infeasible candidates. A recovery sequence is selected from the symbolically validated candidates.}
    \label{fig:recovery-space}
        \vspace{-10pt}
\end{figure}

\subsection{Task Allocation for Resilient Manufacturing}
\label{subsec:sota-planning}

Task allocation approaches for resilient manufacturing can be examined according to their coordination architectures and decision-making mechanisms. Architecturally, these approaches are generally classified as centralized or as decentralized and distributed frameworks~\cite{verma2021MRcoordinationanalysis,ka2024mrta}. Their underlying allocation mechanisms include optimization-based, behavior-based, and learning-based strategies~\cite{seenu2020dynamicMRTA,ka2024mrta}, each seeking to improve robustness, adaptability, and recoverability.

\subsubsection{Centralized Approaches}
Centralized approaches formulate task allocation as a global optimization problem in which a central decision maker assigns resources to manufacturing tasks while satisfying production constraints. These methods typically assume complete knowledge of the manufacturing environment and seek to optimize objectives such as throughput, makespan, resource utilization, or production cost~\cite{chakraa2023centralizeMRTA, kang2019recen, varghese2026hybrid}. Thus, they can generate highly efficient schedules under nominal operating conditions~\cite{cheng2019tareview}. However, disruptions such as sensor failures, robot shutdowns, and communication failures can invalidate the system information underlying these schedules. This has motivated research into more adaptive allocation and recovery mechanisms. Dynamic allocation using model predictive control with mixed-logical dynamic modeling improves processing time and job throughput compared with global planning and rule-based allocation~\cite{xin2024mpcallocation}. Machine-state transitions have also been monitored to dynamically reconfigure manufacturing resources after equipment failures or degradation~\cite{su2022carbon}.

Collectively, centralized task allocation approaches improve resilience through predictive scheduling and machine-state monitoring. However, their reliance on accurate system models and predefined transitions limits adaptation to unforeseen or unmodeled failures. Their dependence on global system information and centralized computation can also create bottlenecks as manufacturing systems become larger and more heterogeneous. This motivates decentralized and distributed alternatives.

\subsubsection{Decentralized and Distributed Approaches}

Decentralized and distributed approaches address single points of failure and the scalability limitations of centralized allocation by distributing decision-making among manufacturing resources. Instead of relying on a central global planner, individual entities coordinate through local decision-making, negotiation, and information exchange. This improves fault tolerance and reduces dependence on centralized infrastructure~\cite{verma2021MRcoordinationanalysis}. Common approaches include~\glspl{mas}, market-based coordination, and behavior-based strategies~\cite{seenu2020dynamicMRTA, ka2024mrta}.

\Glspl{mas} have emerged as a key architectural paradigm for distributed manufacturing, enabling autonomous software agents to coordinate production resources without relying on centralized control~\cite{pulikottil2023agentbased}. A manufacturing agent is typically characterized by autonomy, reactivity, and proactiveness~\cite{jenning1999agent, vogel2015evolution}. Agents make local decisions while coordinating with other agents to achieve system-level production objectives.~\Gls{mas}-based production control can outperform conventional scheduling strategies in realistic job-shop environments by enabling distributed decision-making throughout the manufacturing process~\cite{leusin2018potential}. Recent work has focused on dynamic resource and task allocation, where agents negotiate responsibilities and coordinate manufacturing resources in response to changing operating conditions. Agent coordination and active cooperation have been used to resolve scheduling conflicts and reduce part flow times~\cite{kovalenko2023cooperative}. However, the evaluated disturbance was limited to the introduction of an unexpected high-priority order.

Generalization to multiple or previously unforeseen disruptions remains unexamined. Distributed coordination has been extended through risk-aware scheduling, minimizing deviations from original schedules while improving throughput under uncertainty and nondeterministic operating conditions~\cite{bi2024dynamic}. Still, unforeseen failure modes outside the risk model can compromise recovery. More recently, researchers have begun to integrate learning capabilities into~\glspl{mas} to improve coordination under dynamic conditions. Reinforcement learning has been incorporated into multi-agent scheduling frameworks to enable agents to learn cooperative scheduling policies for handling machine failures and production disturbances~\cite{li2025manufacturing, lv2025multiagent}. Decentralized deep-learning algorithms enable agents to learn, update, and share coordination policies to respond to disruptions~\cite{leng2023manuchainII}. These approaches reduce reliance on manually designed coordination rules by allowing agent behavior to evolve from operational experience. However, their effectiveness depends on the availability of operational data and the quality of the learned policies. 

Despite these advances, existing~\gls{mas} frameworks rely on predefined coordination protocols, learned policies, or optimization objectives that remain bounded by their training data or system models. When manufacturing environments encounter previously unseen failures, novel product specifications, or unexpected recovery scenarios, existing coordination mechanisms are unable to generate recovery strategies without additional human intervention or retraining. These limitations have motivated growing interest in augmenting~\glspl{mas} with higher-level reasoning capabilities, including~\glspl{llm} and symbolic reasoning methods.

\subsection{LLMs in Manufacturing Applications}
\label{subsec:sota-llm}
Traditional manufacturing automation relies on predefined programs and fixed workflows, requiring experts to accommodate changes manually. Recent advances in \glspl{llm} have motivated their integration into manufacturing by leveraging their natural-language understanding and reasoning capabilities~\cite{zhang2025embodied}. \glspl{llm} have been investigated for automated task planning, including generating task sequences, recovering from local execution errors~\cite{Qi2026SymbolicPlanning}, and adapting process plans to unforeseen product requirements~\cite{lim2026adaptive}. Furthermore, \glspl{llm} have been employed to enhance flexibility through dynamic resource matching and production reconfiguration~\cite{Shi2026CognitiveTwins, Yang2026DecentralisedRobots}. Language model reasoning has also been embedded into physical resources to perform task allocation based on capability matching, process precedence, and spatial accessibility~\cite{ye2026lea}. Unlike learning-based approaches that require accumulated experience for adaptive coordination policies, this reasoning is performed at the time of decision without extensive retraining.

These studies demonstrate the potential of \glspl{llm} to enhance manufacturing flexibility. However, a critical challenge remains in enabling manufacturing systems to recover from disruptions beyond predefined process behaviors while ensuring that proposed recovery actions are physically feasible and safe.

\subsection{Logic-Based Methods for Robotic and Manufacturing Systems}
\label{subsec:sota-logic}

\jl{\gls{tl} is a formal language for specifying the temporal order of events~\cite{pnueli1977temporal}. The logic was proposed to verify how programs behave during execution.} It allows ordering and safety requirements to be stated precisely and checked automatically. In robotics,~\gls{ltl} specifications have been used to synthesize controllers that are guaranteed to satisfy motion objectives~\cite{kressgazit2009temporal}. Recent work has been translating natural-language commands into~\gls{tl} for users without formal-methods expertise~\cite{liu2022lang2ltl,xu2025nl2hltl2plan}. Learning-based components have also been combined with~\gls{tl}. For example, prior research has integrated neural motion planning with symbolic task planning to satisfy~\gls{ltl} tasks~\cite{sun2024neurosymbolic}. \gls{llm}-based planners have been paired with~\gls{tl} either to structure task decomposition while retaining formal guarantees~\cite{wang2025conformal}, or to block actions that would violate user-specified safety constraints~\cite{yang2024safetychip}. These studies show that symbolic specifications can constrain data-driven decision-making. However, they assume that the action space and environment abstraction are fixed in advance. A violation is handled by rejecting an action or selecting another from the predefined space.
 
In manufacturing, logic-based methods have been applied to verify control software and to plan system behavior. Model checking of programmable logic controller programs against temporal properties is well established~\cite{ovatman2016overview}. To make such verification usable, temporal logic has been used to automatically check reusable automation components~\cite{ljungkrantz2010formal} and Stateflow control designs for flexible manufacturing systems~\cite{carpanzano2014automated}. These approaches provide design-time guarantees, but they verify a complete model that is fixed before operation. Automated planning has also been used to generate feasible assembly sequences from~\gls{ltl} specifications~\cite{bank2018temporal} and failure-recovery strategies in discrete manufacturing automation~\cite{lei2023artificial}. These planning approaches, however, can only produce sequences composed of actions and state relationships that are already encoded in the formal domain.
 
Across robotics and manufacturing, logic-based methods provide formal guarantees but only within the behaviors represented in their models. When an unexpected fault moves the system to a state with no modeled path to completion, there are no predefined transitions for these methods to select, verify, or plan over. This motivates an approach where candidate recovery behavior is generated beyond the predefined model. This behavior can then be checked for physical feasibility and validated against the safety specifications.

%% file: 30_formulation.tex
\input{tables/table1-nomenclature}

This section provides the formal description for safe and flexible self-recovery from disruptions. The description is based on a~\gls{des} model, \jl{and the behavior of the manufacturing system is modeled using~\gls{fsa}}~\cite{cassandras2007introduction}.
Our proposed framework builds on this model, where states and events are checked for safety and feasibility. 

\subsection{Preliminaries}
\label{subsec:preliminaries}
\jltwo{In this study, we formally model recovery behaviors. The following definitions provide the concepts and notation used to describe these behaviors and their requirements.}
\jl{
\begin{defn}[Finite State Automaton]
\label{defn:fsa}
An~\gls{fsa} is a tuple $G = (X, E, Tr, x_0, X_m)$, where $X$ is a finite set of states, $E$ is a finite set of events, $Tr : X \times E \rightarrow X$ is a partial transition function, $x_0 \in X$ is the initial state, and $X_m \subseteq X$ is the set of marked states. The notation $Tr(x, e)!$ denotes that the transition is defined at state $x$ for event $e$. A sequence of events with transitions defined forms a string $s$. The language generated by $G$ is $L(G) = \{ s \in E^{*} \mid Tr(x_0, s)! \}$, and represents all event sequences that are possible from an initial state. The marked language is $L_m(G) = \{ s \in L(G) \mid Tr(x_0, s) \in X_m \}$. A state $x \in X$ is blocking if no marked state can be reached from that state.
\end{defn}
}

\medskip

\jl{
\begin{defn}[Parallel Composition]
\label{defn:parallel-composition}
Let $G_1$ and $G_2$ be two~\gls{fsa}, where $G_i = (X_i, \allowbreak E_i, \allowbreak Tr_i, \allowbreak x_{0,i}, \allowbreak X_{m,i})$. Their parallel composition is the~\gls{fsa} $G_1 \parallel G_2 = (X_1 \times X_2, \allowbreak E_1 \cup E_2, \allowbreak Tr, \allowbreak (x_{0,1}, x_{0,2}), \allowbreak X_{m,1} \times X_{m,2})$. The transition function $Tr$ synchronizes the shared events~\cite{cassandras2007introduction}. A shared event $e \in E_1 \cap E_2$ is executed by both automata at the same time. For $n$ automata, the parallel composition is $\mathop{\parallel}_{i=1}^{n} G_i$.
\end{defn}
}

\medskip

\jl{
\begin{defn}[Atomic Propositions]
\label{defn:atomic-propositions}
Let $G=(X, \allowbreak E, \allowbreak Tr, \allowbreak x_0, \allowbreak X_m)$ be an~\gls{fsa}. $AP$ denotes a finite set of atomic propositions, where each $p \in AP$ represents a condition that holds or does not hold in a state~\cite{baier2008principles}. The labeling function $\ell : X \rightarrow 2^{AP}$ assigns to each state the set of propositions that hold in that state. A string $s = e_1 e_2 \cdots e_m \in L(G)$ visiting the states $x_0, x_1, \ldots, x_m$ induces the finite trace $\pi(s) = \ell(x_0)\,\ell(x_1)\cdots\ell(x_m) \in (2^{AP})^{*}$.
\end{defn}
}

\medskip

\jl{
\begin{defn}[LTL$_f$ Formula]
\label{defn:ltlf}
Given a set of atomic propositions $AP$, a formula of Linear Temporal Logic over finite traces (LTL$_f$)~\cite{de2015synthesis} is constructed by the grammar
\begin{equation}
  \varphi ::= p \mid \neg \varphi \mid \varphi_1 \wedge \varphi_2
  \mid \mathbf{X} \varphi \mid \varphi_1 \, \mathbf{U} \, \varphi_2,
\end{equation}
where $p \in AP$, and $\mathbf{X}$ and $\mathbf{U}$ denote the \emph{next} and \emph{until} operators, respectively. The derived operators are $\mathbf{F}\varphi = \top \, \mathbf{U} \, \varphi$ (\emph{eventually}) and $\mathbf{G}\varphi = \neg \mathbf{F} \neg \varphi$ (\emph{always}).
\jltwo{LTL$_f$ formulas are interpreted over finite traces, following the semantics in~\cite{de2015synthesis}. A string $s$ satisfies $\varphi$ when its trace $\pi(s)$ satisfies $\varphi$, denoted by $\pi(s) \models \varphi$.}
\end{defn}
}







\subsection{Recovery Problem}
\label{subsec:formulation}

\jl{When unexpected faults disrupt predefined manufacturing behavior, the system cannot complete the remaining operations with its predefined behavior.}
This section formulates the runtime recovery problem. It defines the plant behavior, post-fault system state, and the feasibility and safety requirements that recovery actions must satisfy to restore system operation at runtime. 

\subsubsection{Plant Behavior}
\label{subsubsec:plant-behavior}

To describe the predefined behavior available to the manufacturing system and determine when recovery behavior is required, each manufacturing resource is represented by its plant model. The behavior of each manufacturing resource $r_i$ is modeled by~\gls{fsa}, $G_i = (X_i, E_i, Tr_i, x_{0,i}, X_{m,i})$ \jl{(\Cref{defn:fsa})}, where the states represent the progress of the assigned resource operation, and the events correspond to task-level actions predefined for the manufacturing process~\cite{kovalenko2019dynamic}.
\jl{The language $L(G_i)$ is the set of action sequences that the resource can execute. The marked states in $X_{m,i}$ represent the completion of the assigned operation. The marked language $L_m(G_i)$ contains the sequences that complete the operation.}
The joint behavior of $n$ interacting resources can be represented by the parallel composition $G=\mathop{\parallel}_{i=1}^{n} G_i$ \jl{(\Cref{defn:parallel-composition})}, where shared events among the resources are synchronized~\cite{anbarani2024modeling,cassandras2007introduction}. 
\jl{Finite traces are used because the manufacturing operations considered in this work consist of a finite number of tasks.}


\subsubsection{Execution Primitives}
\label{subsubsec:execution-primitives}

\jl{The executable behavior of each resource $r_i$ consists of a finite set of parameterized execution primitives $\mathcal{P}_i$~\cite{pedersen2016robot, hujo2025model}. \jltwo{In this work, these primitives include moving to a pose, grasping a part, and starting a machining job.} For each primitive $\rho\in\mathcal{P}_i$, let $\Theta_{i,\rho}$ be its parameter domain (e.g., motion range or available tool set) and $\boldsymbol{\theta}_{\rho}\in\Theta_{i,\rho}$ be a specific parameter assignment (e.g., motion target or selected tool). The resource condition is represented by $v_i=(v_{i,1},\ldots,v_{i,n_i})\in V_i$, where $V_i$ denotes the resource condition space of $r_i$. The variables are resource-specific and can represent discrete or continuous information. The \emph{preconditions} of $\rho$ are given by the set $\hat{V}_{\rho}\subseteq V_i$ of resource conditions from which $\rho$ can start. The \emph{execution constraints}, such as workspace bounds, tool compatibility, or material availability, are given by the set $\hat{\Theta}_{i,\rho}(v_i,v_i')\subseteq\Theta_{i,\rho}$ of parameter assignments that can be executed between two resource conditions $v_i,v_i'\in V_i$. The \emph{effects} of $\rho$ are given by the set $\hat{V}'_{\rho}\subseteq V_i$ of resource conditions that $\rho$ can produce.}

\subsubsection{Unexpected Faults}
\label{subsubsec:unexpected-faults}

Manufacturing resources can encounter runtime disturbances that cause their observed behavior to deviate from the behavior represented by $G_i$. Examples include machine breakdown, part slippage, sensing errors, or material unavailability. Faulty behavior of resources in manufacturing systems refers to events or state transitions that deviate from planned operations. In this work, faults are classified into expected and unexpected cases. Expected faults refer to abnormal behaviors that are represented in the~\gls{des} model through fault events or fault states~\cite{sampath1995diagnosability}. Unexpected faults are abnormal runtime conditions that are not explicitly represented in the execution model. For unexpected faults, the corresponding fault event, state, or transition is not defined in advance. After the failure is observed \jltwo{(given A.1 in~\Cref{subsubsec:problem-statement}),} the fault event and state are updated in the execution model such that
\vspace{-0.3\baselineskip}  
\begin{equation}
\phi_{j,i} \in E_{f,i} \subseteq E_i,
\qquad
x_{F,i} \in X_{f,i} \subseteq X_i,
\end{equation}
where $\phi_{j,i}$ is the fault event observed from the nominal execution state $x_{j,i}$, $x_{F,i}$ is the fault state, and $E_{f,i}$ and $X_{f,i}$ are the sets of fault events and fault states of $r_i$. The observed failure is then represented as a transition from the nominal state to the fault state
\vspace{-0.3\baselineskip}  
\begin{equation}
Tr_i(x_{j,i}, \phi_{j,i}) = x_{F,i}.
\end{equation}
These fault events cannot be prevented once the physical condition occurs. 

\subsubsection{Recovery Requirements}
\label{subsubsec:recovery-requirements}

Following an unexpected fault, the predefined plant may no longer contain a sequence of events through which the manufacturing process can reach a marked state. For fault conditions, this study formulates recovery as the synthesis of additional task-level events beyond the predefined plant behavior. \jltwo{These events can include rerouting a part with another resource or processing it with another machine.} Let $e_k^R$ denote a candidate recovery event for resource $r_i$, representing a proposed transition from the current state $x$ to a candidate recovery state $x_k^R$. Unlike a predefined event $e_{j,i}\in E_i$, whose executable task function is specified as part of the manufacturing process, $e_k^R$ is not assumed to have a predefined implementation. A candidate recovery event must therefore satisfy two requirements before it can be incorporated into the plant behavior: \emph{feasibility} and \emph{safety}. \emph{Feasibility} determines whether the proposed transition can be realized by the resource. \emph{Safety} determines whether the transition is admissible under the active system-level requirements.

\paragraph{\textbf{Feasibility}}
\label{subsubsec:feasibility-definition}


\jl{For a predefined event $e_{j,i}\in E_i$, its executability from a plant state $x$ is determined by whether the transition $Tr_i(x,e_{j,i})$ is defined. However, a candidate recovery event $e_k^{R}$ is not contained in $E_i$ and therefore has no predefined transition in $Tr_i$. The current resource condition associated with $x$ is represented by $v_i$. Let $\mathit{PC}_k$ be a finite composition of parameterized primitives $\rho_1,\ldots,\rho_h\in\mathcal{P}_i$ (\Cref{subsubsec:execution-primitives}), expressed as
\vspace{-0.3\baselineskip}
\begin{equation}
\mathit{PC}_k=
\left\langle
\rho_1(\boldsymbol{\theta}_1),\ldots,
\rho_h(\boldsymbol{\theta}_h)
\right\rangle,
\label{eq:primitive_composition}
\end{equation}
where $h\geq1$ denotes the number of primitives in $\mathit{PC}_k$. To determine whether $\mathit{PC}_k$ realizes $e_k^R$, its resulting condition must be compared with the resource condition associated with $x_k^R$. Let $v_i'\in V_i$ denote this required resource condition. The preconditions and the execution constraints of each primitive are checked during feasibility validation (see~\Cref{subsubsec:feasibility-validation}) by the execution function $C_{\rho}$, with $C_{\rho}(v_i,v_i',\boldsymbol{\theta}_{\rho})=1$ when $v_i\in\hat{V}_{\rho}$ and $\boldsymbol{\theta}_{\rho}\in\hat{\Theta}_{i,\rho}(v_i,v_i')$. The effect of the composition is given by the resource transition function $\mu_i:V_i\times\mathcal{P}_i^{*}\rightharpoonup V_i$, which returns the resource condition produced by applying $\mathit{PC}_k$ to $v_i$. The composition is valid when $C_{\rho}=1$ for each of its primitives.} \jltwo{For example, $C_{\rho}=1$ for a motion to a part when the part is within the robot's reach, and $C_{\rho}=0$ otherwise.}

\paragraph{\textbf{Safety}} 
\jl{Feasibility alone does not guarantee that a candidate recovery event is admissible. A physically realizable transition can still violate system-level requirements.} \jltwo{A robot can remove a part from a machine, but only after the machining is finished.} Such requirements are represented by the set of LTL$_f$ specifications $\Phi=\{\varphi_1,\ldots,\varphi_q\}$ over the atomic propositions $AP$ (Definitions~\ref{defn:atomic-propositions} and~\ref{defn:ltlf}). For any execution string $s$, $\pi(s)\in(2^{AP})^*$ denotes the proposition trace induced by the labeling function $\ell$. Each specification $\varphi\in\Phi$ can be translated into a~\gls{dfa} $\mathcal{A}_{\varphi}$, an automaton that accepts the finite traces satisfying $\varphi$~\cite{de2015synthesis}. The set of traces accepted by $\mathcal{A}_{\varphi}$ is denoted by $\mathcal{L}(\mathcal{A}_{\varphi})$.

\begin{figure*}[t]
\smallskip
\smallskip
    \centering
    \includegraphics[width=.95\textwidth]{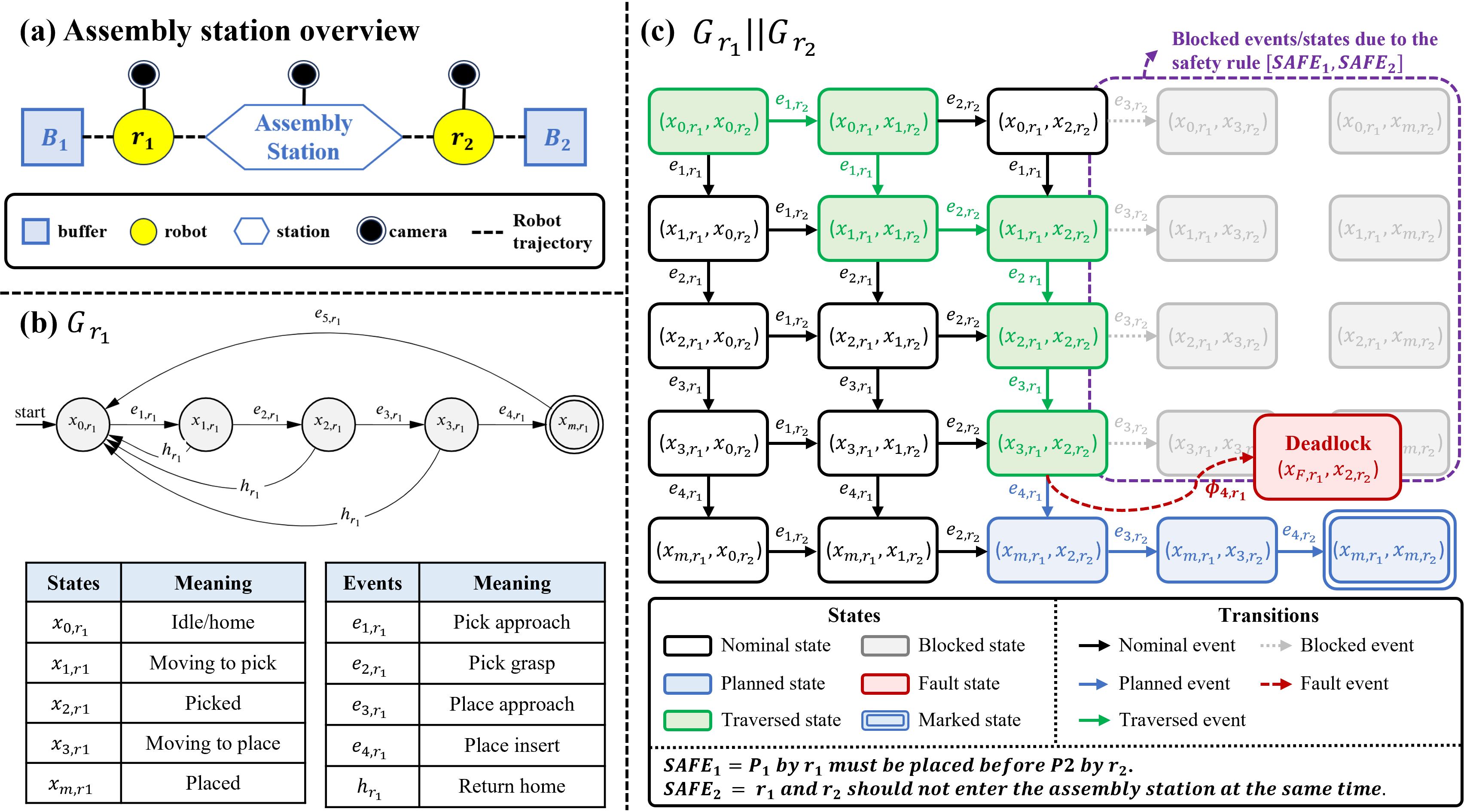}
    \caption{Illustrative two-robot assembly example: (a) assembly-cell configuration, (b) local plant model $G_{r_1}$, and (c) coordinated behavior of $G_{r_1}\parallel G_{r_2}$. A local failure $\phi_{4,r_1}$ interrupts robot $r_1$, while the safety requirements prevent robot $r_2$ from proceeding, resulting in the system-level deadlock $(x_{F,r_1},x_{2,r_2})$.}
    \label{fig:problem-formulation}
    \vspace{-15pt}
\end{figure*}

\subsubsection{Problem Statement}
\label{subsubsec:problem-statement}

This research defines the runtime recovery problem as follows. Given a manufacturing system represented by the joint plant $G$, an unexpected fault leads the system to reach a post-fault state $x_F$. From this state, the predefined behavior provides no path to process task completion. Therefore, the goal is to identify a finite sequence of task-level recovery events. Each event must be feasible for its assigned resource, and the resulting behavior must be safe under system-level safety requirements. This sequence must restore a path back to a marked state. To define this runtime recovery problem, the following assumptions are made: 
{
\begin{list}{}{\setlength{\leftmargin}{0.7cm}\setlength{\labelwidth}{1.0cm}\setlength{\itemindent}{0cm}\setlength{\topsep}{2pt}\setlength{\partopsep}{0pt}\setlength{\parsep}{0pt}\setlength{\itemsep}{2pt}}
    \item[A.1] \jl{The post-fault state and the relevant resource conditions are known.}
    \item[A.2] Each resource $r_i$ provides a finite set of parameterized primitives $\mathcal{P}_i$ with known preconditions, execution constraints, and effects, as defined in~\Cref{subsubsec:execution-primitives}.
    \item[A.3] The safety specifications $\Phi$ and the atomic propositions $AP$ are predefined.
\end{list}
}
These assumptions define the scope of the runtime recovery problem. Under A.1, this work focuses on faults that can be sensed or reported. The methods for fault detection and state estimation are outside the scope. A.2 provides the primitive-level information needed to assess recovery feasibility. These descriptions specify only the execution requirements and effects of each primitive. They do not encode task-specific dependencies needed to compose a symbolic plan. A.3 provides the safety specifications needed to assess recovery safety. They are the same specifications used for nominal operation.

Under these assumptions, this work addresses the runtime recovery challenges~\textit{RC1} and~\textit{RC2} discussed in~\Cref{sec:introduction}. \textit{RC1} concerns identifying task-level recovery behavior beyond the predefined plant model. The post-fault string $s_F$ represents the events executed up to $x_F$, including \jltwo{the unexpected fault $\phi_{j,i}$.} Since the predefined plant provides no path from $x_F$ to a marked state, \textit{RC1} requires identifying a finite recovery string:
\vspace{-0.3\baselineskip}
\begin{equation}
s^R=e_1^Re_2^R\cdots e_m^R,
\qquad m\geq1.
\label{eq:recovery_string}
\end{equation}
\jl{Each $e_k^R$ is a candidate recovery event beyond the predefined plant behavior. Let $G^R$ be the resulting plant with the recovery transitions.} The recovery string must take the system from $x_F$ to a state where a nominal continuation $s_N\in E^*$ can complete the task:
\vspace{-0.3\baselineskip}
\begin{equation}
\exists\,s_N\in E^*:\quad
s_Fs^Rs_N\in L_m(G^R).
\label{eq:recovery_completion}
\end{equation}
A recovery string $s^R$ satisfying Eq.~\ref{eq:recovery_completion} is nonblocking, because the state reached after $s^R$ is not blocking.

\textit{RC2} requires verifying that the candidate events in $s^R$ form a feasible and safe recovery. Let $i(k)$ denote the resource assigned to $e_k^R$. Using the \emph{feasibility} definition above, resource feasibility must hold for every event in $s^R$:
\vspace{-0.3\baselineskip}
\begin{equation}
\forall k\in\{1,\ldots,m\},\;
\exists\,\mathit{PC}_k:\quad
\mu_{i(k)}
\left(v_{i(k)},\mathit{PC}_k\right)
=
v_{i(k)}'.
\label{eq:recovery_sequence_feasibility}
\end{equation}
For the continuation of string $s_N$ satisfying Eq.~\ref{eq:recovery_completion}, the complete recovered events must satisfy the safety specification:
\vspace{-0.3\baselineskip}
\begin{equation}
\forall\varphi\in\Phi,\qquad
\pi(s_Fs^Rs_N)
\in
\mathcal{L}(\mathcal{A}_{\varphi}).
\label{eq:recovery_sequence_safety}
\end{equation}
Thus, the recovery string, $s^R$, can be incorporated into $G^R$ only when feasibility condition Eq.~\ref{eq:recovery_sequence_feasibility} and safety condition Eq.~\ref{eq:recovery_sequence_safety} both hold.

\subsubsection{Illustrative Failure Example}
\label{subsubsec:failure-example}

The following failure example illustrates the problem addressed in this study. An unexpected fault can lead to a system-level deadlock, leaving the system unable to reach a marked state with its predefined behavior. Consider the two-robot assembly shown in~\Cref{fig:problem-formulation}(a). Robots $r_1$ and $r_2$ perform pick-and-place operations to transport parts $P_1$ and $P_2$ from buffers $B_1$ and $B_2$, respectively, to a shared assembly station. As shown in~\Cref{fig:problem-formulation}(b), the modeled behavior of each robot $r_i$ is represented by the plant $G_{r_i}$. The states $x_{j,r_i}$ describe the progress of its pick-and-place operation, while the events $e_{j,r_i}$ represent discrete actions. Each robot begins at its initial state $x_{0,r_i}$ and reaches its marked state $x_{m,r_i}$, completing the assembly. The joint behavior of the two robots is represented by the parallel composition $G = G_{r_1} \parallel G_{r_2}$ and shown in~\Cref{fig:problem-formulation}(c). Each state of $G$ is a joint state $(x_{j,r_1},x_{k,r_2})$ describing the simultaneous progress of both robots. In this example, the joint behavior is subject to two safety requirements: $P_1$ must be placed before $P_2$ ($SAFE_1$), and the robots must not occupy the shared assembly area simultaneously ($SAFE_2$). Under normal operation, the robots can execute a safe sequence
of events and eventually reach the joint marked state
$(x_{m,r_1},x_{m,r_2})$. However, suppose that an unexpected fault $\phi_{4,r_1}$ occurs while $r_1$ attempts to place $P_1$. The fault drives the system to the post-fault joint
state $x_F=(x_{F,r_1},x_{2,r_2})$. At this state, $r_1$ has no predefined transition through which it can complete
its interrupted operation. Robot $r_2$ also cannot proceed because $P_1$ remains failed, and placing $P_2$ would violate the required assembly order. Thus, no safe event is enabled at $x_F$, resulting in the system-level deadlock. Recovery actions must be synthesized dynamically at runtime because they are not represented in the plant $G$. Otherwise, resuming the assembly would require manual intervention.

%% file: tables/table1-nomenclature.tex
\begin{table}[htbp]
\centering
\footnotesize
\renewcommand{\arraystretch}{1.0}
\setlength{\tabcolsep}{4pt}
\caption{Nomenclature}
\label{tab:nomenclature}
\begin{tabularx}{\columnwidth}{@{}l>{\raggedright\arraybackslash}X@{}}
\toprule
\multicolumn{2}{l}{\quad\textit{General Terms}}\\
\cmidrule(l{0.4cm}r{0.4cm}){1-2}
PA & Product agent \\
RA & Resource agent \\
CCA & Central controller agent \\
LLM & Large language model \\
$\mathcal{K}$ & Knowledge base \\
\addlinespace[3pt]

\multicolumn{2}{l}{\quad\textit{Plant Behavior and Faults}}\\
\cmidrule(l{0.4cm}r{0.4cm}){1-2}
$G_i,\,G$ & Plant of resource $r_i$ and joint plant \\
$Tr_i$ & Transition function of $G_i$ \\
$L(G),\,L_m(G)$ & Generated and marked languages of $G$ \\
$e_{j,i},\,\phi_{j,i}$ & Predefined task event and unexpected fault event \\
$x_{F,i},\,x_F$ & Local and joint post-fault states \\
\addlinespace[3pt]

\multicolumn{2}{l}{\quad\textit{Recovery Behavior}}\\
\cmidrule(l{0.4cm}r{0.4cm}){1-2}
$G^R$ & Plant incorporating recovery transitions \\
$s_F,\,s_N$ & Executed string ending at $x_F$ and remaining nominal continuation \\
$s^R,\,s_k^R$ & Recovery string and its accepted prefix of length $k$ \\
\addlinespace[2pt]
$e_k^R,\,x_k^R$ & Recovery event and its projected successor state \\
$i(k)$ & Index of the resource assigned to $e_k^R$ \\
$R_{\mathrm{neural}}$ & Generated candidate recovery strings \\
$R_{\mathrm{feasible}}$ & Candidates satisfying resource feasibility \\
$R_{\mathrm{safe}}$ & Candidates admitting a safe nominal completion \\
$R^*$ & Admissible set, $R_{\mathrm{feasible}}\cap R_{\mathrm{safe}}$ \\
\addlinespace[3pt]

\multicolumn{2}{l}{\quad\textit{Feasibility and Primitive Composition}}\\
\cmidrule(l{0.4cm}r{0.4cm}){1-2}
$V_i;\,v_i,\,v_i'$ & Condition space; current and intended conditions \\
$\mathcal{P}_i,\,\rho$ & Primitive set of $r_i$ and an individual primitive \\
$\mathcal{P}_{i,k}^{R}$ & Primitives associated with $e_k^R$ \\
$\Theta_{i,\rho},\,\boldsymbol{\theta}_{\rho}$ & Primitive parameter domain and parameter assignment \\
$\hat{V}_{\rho},\,\hat{V}'_{\rho},\,\hat{\Theta}_{i,\rho}$ & Preconditions, effects, and execution constraints of $\rho$ \\
$C_{\rho}$ & Execution function for $\rho$ \\
$\mathit{PC}_k$ & Ordered primitive composition for $e_k^R$ \\
$\mu_i$ & Resource-condition transition function \\
\addlinespace[3pt]

\multicolumn{2}{l}{\quad\textit{Safety Specifications}}\\
\cmidrule(l{0.4cm}r{0.4cm}){1-2}
$AP,\,\ell$ & Atomic proposition set and state-labeling function \\
$\pi(s)$ & Proposition trace induced by string $s$ \\
$\Phi,\,\varphi$ & Safety specification set and an individual formula \\
$\mathcal{A}_{\varphi},\,\mathcal{L}(\mathcal{A}_{\varphi})$ & DFA for $\varphi$ and its accepted language \\
\bottomrule
\end{tabularx}
\vspace{-15pt}
\end{table}

%% file: 40_architecture.tex
\begin{figure*}[t]
\smallskip
\smallskip
    \centering
    \includegraphics[width=.95\textwidth]{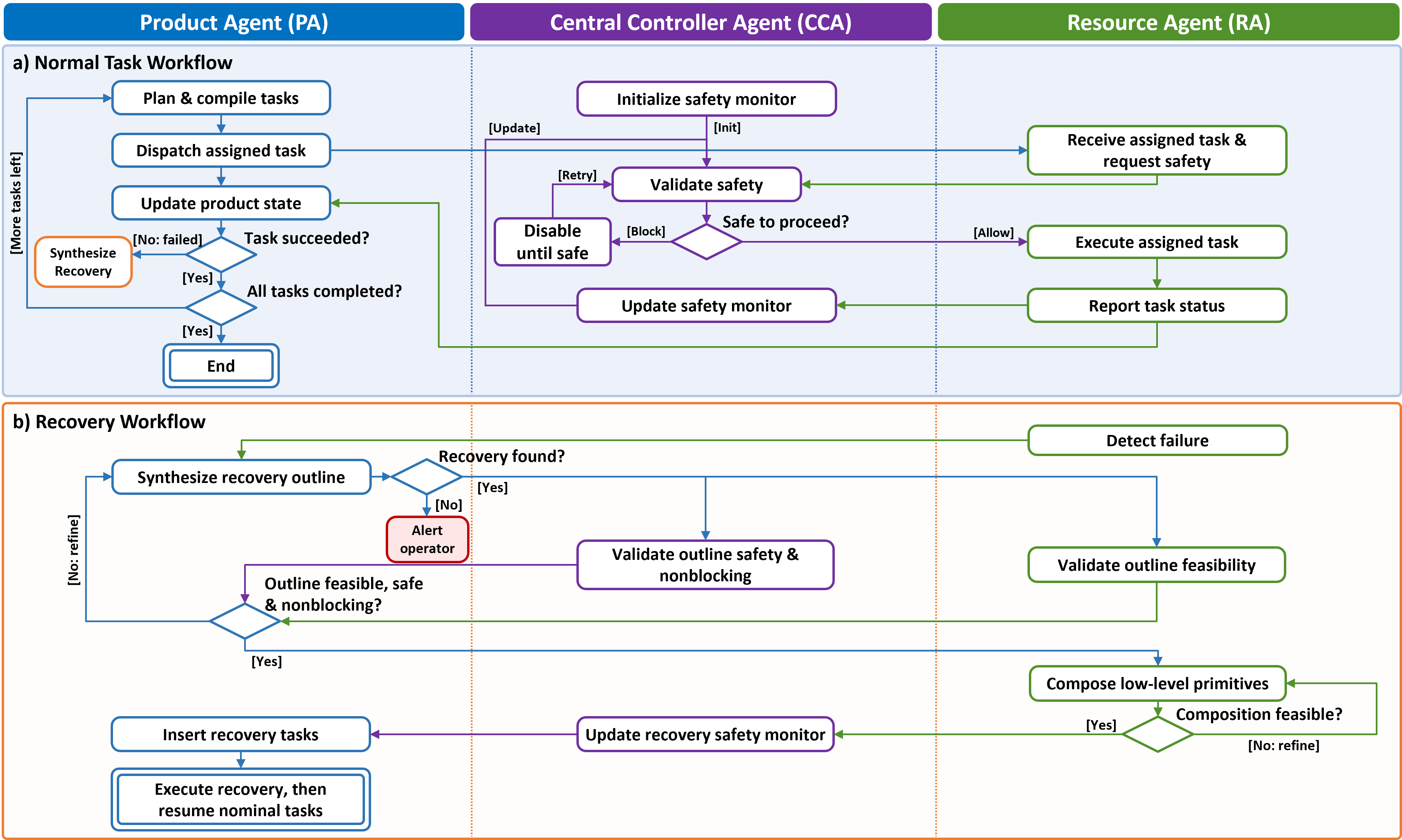}
    \caption{Workflow of the proposed multi-agent recovery framework. (a) Normal task coordination among~\gls{pa},~\gls{cca}, and~\gls{ra}. (b) Recovery workflow following a task failure. A~\gls{pa} synthesizes a recovery outline, while the~\gls{cca} and~\gls{ra} validate its safety and feasibility, respectively. The~\gls{ra} then composes the primitives to execute the recovery tasks.}
    \label{fig:workflow}
    \vspace{-15pt}
\end{figure*}

The proposed architecture introduces a multi-agent framework that enables safe and flexible recovery behaviors beyond predefined plant models. To support this process, the architecture adopts a structure based on \glspl{pa}, \glspl{ra}, and a \gls{cca}, as shown in~\Cref{fig:workflow}. Several manufacturing \gls{mas} architectures use this structure to separate product requirements, resource capabilities, and system-level coordination~\cite{kovalenko2022toward}. In this structure, \glspl{pa} manage the processing requirements of physical parts, while \glspl{ra} represent manufacturing resources and support task execution through coordination with the \glspl{pa}~\cite{kovalenko2019model}. The \gls{cca} validates the resulting task behavior against system-level execution and safety requirements~\cite{lim2026logic}. This work extends these agent roles to support neuro-symbolic self-recovery. The \gls{pa} synthesizes candidate recovery tasks, the \glspl{ra} evaluate whether the required behavior can be realized with their capabilities, and the \gls{cca} validates the resulting behavior against safety requirements. The following subsections describe the system workflow and the proposed neuro-symbolic recovery process.

\subsection{System Workflow}

The system operates through two workflows: normal task and recovery. This subsection describes how the \gls{pa}, \glspl{ra}, and \gls{cca} exchange task and state information, where normal execution is interrupted, and how coordination changes when recovery is triggered.

\subsubsection{Normal Task Workflow}

Product requirements are translated into task plans that guide execution across resources. Maintaining this execution context supports ongoing task coordination and provides the information needed to adapt the workflow when recovery is required. Therefore, this work follows the model-based approach~\cite{kovalenko2019dynamic, kovalenko2019model} to track executed events and the resulting product and resource states. \Cref{fig:workflow}(a) presents the normal task workflow where operations proceed through events represented in plant $G$. Each~\gls{pa} organizes the processing requirements of its associated product and generates the corresponding task plan. The product plans are compiled through parallel composition to maintain a runtime representation of their joint progress. This joint state is updated as tasks execute to provide the~\gls{cca} to evaluate the active safety specifications $\Phi$. Before task execution begins, the~\gls{cca} initializes the safety monitor associated with $\Phi$. 

Each~\gls{pa} dispatches its next task to the corresponding~\gls{ra}. A task assigned to resource $r_i$ corresponds to a predefined event $e_{j,i}\in E_i$. The~\gls{ra} requests~\gls{cca} if the task is safe to execute. The~\gls{cca} evaluates the safety using the current trace $\pi(s)$ and either authorizes the event or keeps it disabled until it is safe. Following the execution, the~\gls{ra} reports the observed outcome. The~\gls{pa} updates the product state, while the~\gls{cca} updates its safety monitor.

While normal task execution follows the transitions represented in $G$, an unexpected fault $\phi_{j,i}$ interrupts $e_{j,i}$ and prevents the~\gls{ra} from reaching the successor state expected by the~\gls{pa}. The~\gls{ra} reports to the~\gls{pa} and~\gls{cca} with the observed local state $x_{F,i}$ and the relevant resource conditions. Due to this failure, the~\gls{pa} cannot advance the existing product plan because the observed state no longer matches the expected successor state. The~\gls{ra} can report the physical condition but has no new task-level behavior to execute. Normal coordination, therefore, cannot connect $x_F$ to the remaining product plan. The system enters the recovery workflow at $x_F$ to reconnect the interrupted execution with the remaining product plan.

\subsubsection{Recovery Workflow}

Manufacturing operations depend on resource availability, product conditions, and task dependencies. Disruptions can change these conditions during execution, preventing tasks from proceeding as planned and delaying product completion~\cite{ouelhadj2009survey}. Manufacturers often implement recovery procedures in advance for selected failures. Planning-based approaches can generate recovery sequences from available control primitives. However, they require the relevant actions and state relationships to be represented in a formal planning domain~\cite{lei2023artificial}. 

The proposed recovery workflow, shown in~\Cref{fig:workflow}(b), organizes the exchange of failure context, recovery outlines, and validation feedback among the~\gls{pa},~\gls{ra}, and~\gls{cca} to develop a safe and feasible recovery response. Upon receiving the failure context from the~\gls{ra}, the~\gls{pa} uses the post-fault state $x_F$ and the remaining requirements to generate a recovery outline. The outline identifies the proposed tasks, feasible resources, and intended state goals. The~\gls{pa} sends this outline to the corresponding~\glspl{ra} and the~\gls{cca} for validation. 

The~\glspl{ra} perform capability-based feasibility validation of their assigned tasks, while the~\gls{cca} validates the proposed behavior against the safety requirements $\Phi$ and the nonblocking condition. The~\gls{ra} and~\gls{cca} return their validation outcomes to the~\gls{pa}. If~\gls{ra} or~\gls{cca} rejects the outline, the~\gls{pa} uses the feedback to revise the proposed tasks and resubmits the candidate. \jltwo{If there is no acceptable outline found within a preset number of iterations, the system alerts the operator.} 
Once the outline passes both validations, the~\glspl{ra} compose the primitives needed to execute the recovery tasks. The~\gls{cca} then updates the safety monitor to include the newly introduced states and events. The monitor covers interactions between recovery and normal tasks. Detailed methods for recovery synthesis, primitive composition, and safety monitor construction are provided in~\Cref{sec:recovery}.

\begin{figure*}[t]
\smallskip
\smallskip
    \centering
    \includegraphics[width=.95\textwidth]{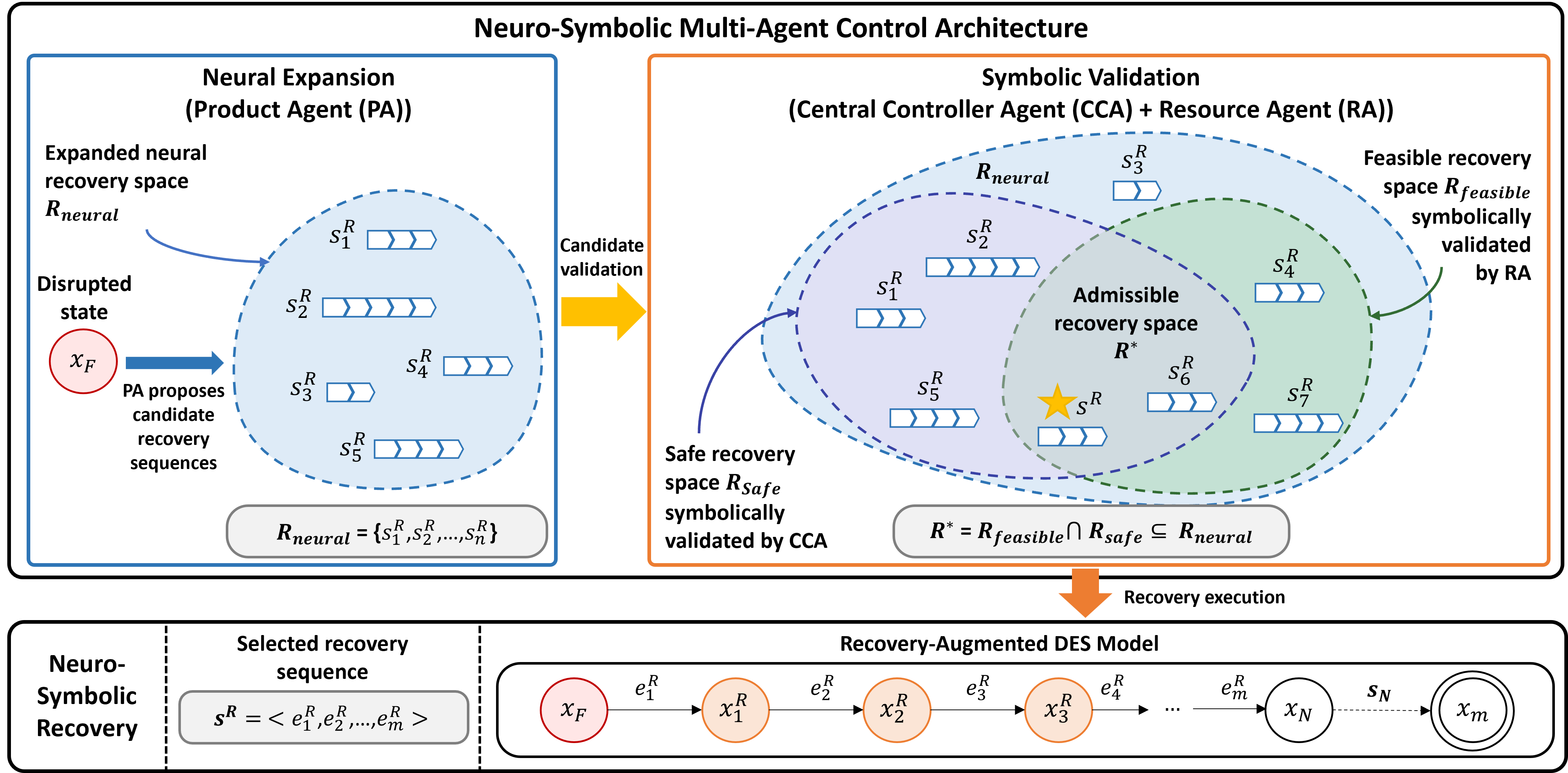}
    \caption{Proposed recovery architecture for multi-agent manufacturing systems, showing the interaction among the RA, PA, and CCA for failure grounding, recovery-task generation, planning, safety validation, and execution.}
    \label{fig:architecture}
    \vspace{-15pt}
\end{figure*}

\subsection{Neuro-Symbolic Architecture}
\label{subsec:neuro-symbolic-architecture}

The proposed neuro-symbolic architecture, as shown in~\Cref{fig:architecture}, supports agent interactions for safe and feasible self-recovery through two components: neural candidate generation and symbolic validation. The~\gls{pa}'s generation of recovery outlines forms the neural component. The~\gls{ra}'s feasibility validation and the~\gls{cca}'s safety validation form the symbolic component. Neural generation expands the recovery behavior considered beyond the predefined plant $G$. However, the proposals are not guaranteed to satisfy the feasibility and safety requirements. Symbolic validation applies these requirements to identify the admissible recovery space. 

\subsubsection{Neural Candidate Generation}

Unexpected manufacturing faults can create a gap between the capabilities available in the system and the task-level behavior represented in $G$. Since the~\gls{pa} manages the product’s task progress and remaining processing requirements, the~\gls{pa} proposes candidate recovery strings for its associated product beyond the predefined plant behavior. For example, if a part slips during handling, it requires an additional retrieval task outside its predefined processing plan. The neural expansion illustrated on the left side of~\Cref{fig:architecture} addresses \textit{RC1} without requiring that every recovery needs be specified in advance. The resulting candidate recovery space is $R_{\mathrm{neural}}=\{s_1^R,s_2^R,\ldots,s_N^R\}$, where $N$ is the number of candidate strings.

\subsubsection{Symbolic Validation}

Symbolic validation addresses~\textit{RC2} by determining which candidates in $R_{\mathrm{neural}}$ satisfy the recovery requirements introduced in the problem formulation. A proposed recovery must be executable by the assigned resources and satisfy the safety requirements. These candidate spaces can be filtered through capability-based feasibility and system-level safety validation. 

Let $R_{\mathrm{feasible}}\subseteq R_{\mathrm{neural}}$ be the candidate strings satisfying the feasibility condition in Eq.~\ref{eq:recovery_sequence_feasibility}. For every event $e_k^R$, the assigned~\gls{ra} checks whether its resource can produce the condition required by the intended successor state $x_k^R$. These execution constraints include workspace limits, tool compatibility, and material availability. \jltwo{Feasibility must hold for every event under the conditions established at the current resource position in the recovery string.}

As discussed in~\Cref{subsubsec:recovery-requirements}, resource feasibility alone does not guarantee that a recovery candidate satisfies the system-level safety requirements. \jltwo{Let $R_{\mathrm{safe}}\subseteq R_{\mathrm{neural}}$ be the candidates that admit a nominal continuation $s_N$ satisfying both the nonblocking condition in Eq.~\ref{eq:recovery_completion} and the safety condition in Eq.~\ref{eq:recovery_sequence_safety}.} The~\gls{cca} evaluates the corresponding proposition trace $\pi(s_Fs^Rs_N)$ against the safety automata $\mathcal{A}_{\varphi}$ for all $\varphi\in\Phi$. \jltwo{This validation considers the safety among recovery candidates with the current execution behavior and the remaining product plan.}

As depicted on the right side of~\Cref{fig:architecture}, the admissible recovery space is
\vspace{-0.3\baselineskip}
\begin{equation}
R^*=R_{\mathrm{feasible}}\cap R_{\mathrm{safe}}
\subseteq R_{\mathrm{neural}}.
\label{eq:admissible_recovery_space}
\end{equation}
Candidates in $R^*$ satisfy both validation requirements. If $R^*=\emptyset$, none of the generated candidates is admissible under the specified conditions. For an accepted candidate $s^R\in R^*$, the validated recovery path illustrated at the bottom of~\Cref{fig:architecture} is:
\vspace{-0.3\baselineskip}
\begin{equation}
x_F\xrightarrow{e_1^R}x_1^R
\xrightarrow{e_2^R}x_2^R
\cdots\xrightarrow{e_m^R}x_m^R,
\label{eq:candidate-recovery-path}
\end{equation}
where $x_k^R$ is the successor state after recovery event $e_k^R$. The arrows represent proposed transitions beginning at the observed post-fault state $x_F$. The endpoint $x_m^R$ allows continuation of the remaining product plan.

%% file: 50_recovery.tex
\begin{figure}[pos=t]
\smallskip
\smallskip
    \captionsetup{belowskip=-1pt}
    \includegraphics[width=.48\textwidth]{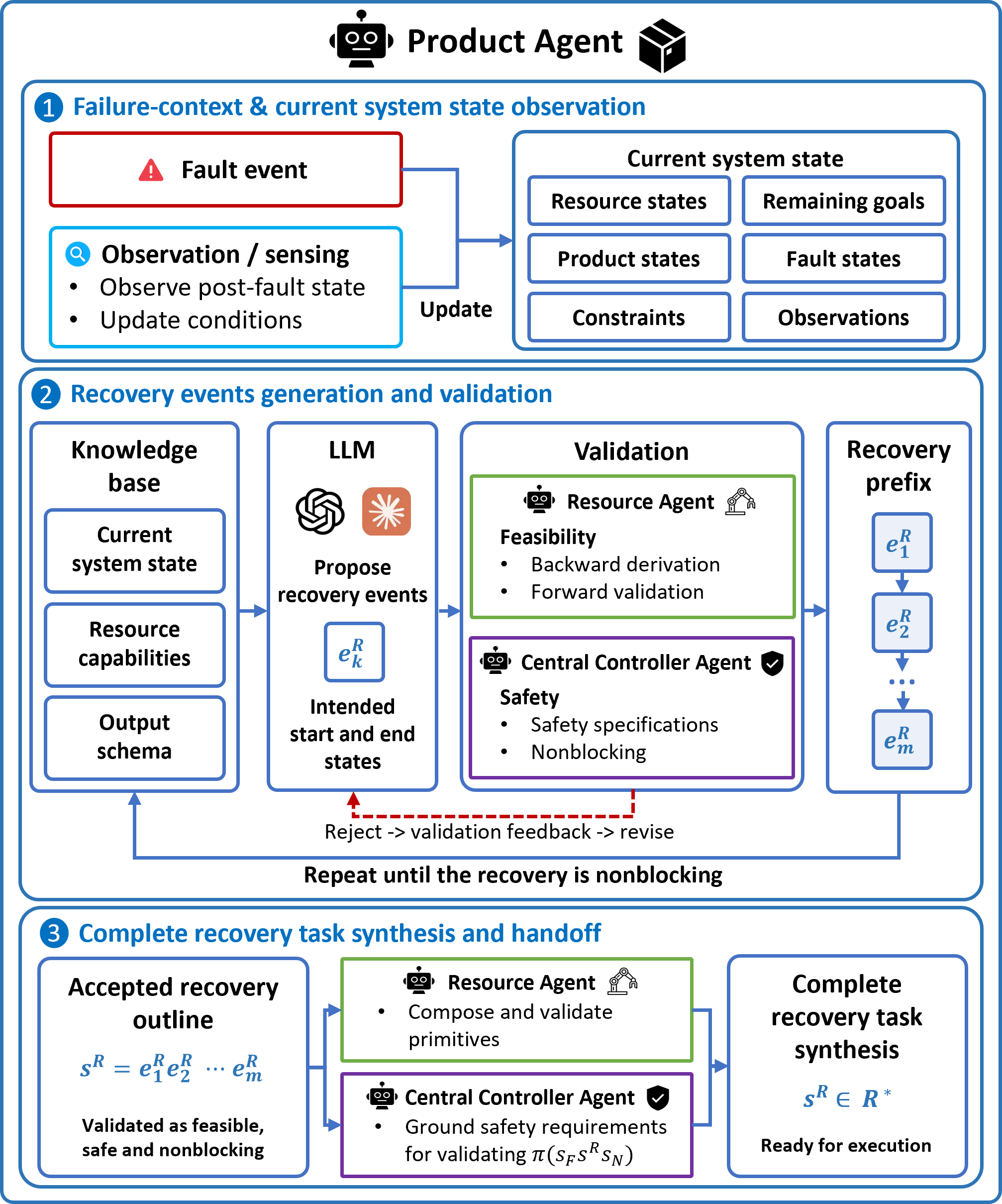}
    \caption{Recovery task synthesis from the observed post-fault state. The~\gls{pa} generates recovery events, while the~\glspl{ra} and~\gls{cca} validate their feasibility and safety. The completed outline is nonblocking and proceeds to primitive composition and safety synthesis for execution.}
    \label{fig:recovery-outline}
        \vspace{-20pt}
\end{figure}

This section details recovery task synthesis, primitive composition, and safety monitor construction, which connect the observed post-fault condition to the remaining product plan.

\subsection{Recovery Task Synthesis}
\label{subsec:task-synthesis}

The neuro-symbolic architecture introduced in the previous section defines recovery through neural candidate generation followed by symbolic validation. This subsection details how these components are coordinated to construct the recovery string $s^R$ at runtime. As shown in~\Cref{fig:recovery-outline}, the procedure grounds the post-fault recovery context, synthesizes and validates the recovery outline, and passes the completed outline to primitive composition and safety synthesis.

Recovery needs to account for the physical conditions produced by the fault because the expected nominal state no longer describes the system. \jltwo{As illustrated in the first section of~\Cref{fig:recovery-outline}, the \gls{pa} therefore updates the knowledge base $\mathcal{K}$ with the failure context, observed resource and product conditions, remaining goals, and constraints, initializing synthesis at $x_0^R=x_F$.} The~\gls{llm} then requests the needed knowledge from $\mathcal{K}$ dynamically through lookups, which are requests for individual facts.

\jltwo{In the second section of~\Cref{fig:recovery-outline},} the~\gls{pa} uses the~\gls{llm} to propose recovery events from the projected state and available resource capabilities. A proposal can contain a single event or a sequence of events. A common output schema specifies the assigned resource and intended start and end states of each event. The intended end state can also include the condition $v_j'$ of another resource $r_j$ changed by the event, such as a station receiving a part. These states provide conditions for validation even when the transition is absent from $Tr_i$. The proposed events are validated in order, and candidates passing the~\gls{ra}'s feasibility validation and the~\gls{cca}'s safety validation extend the recovery prefix:
\vspace{-0.3\baselineskip}
\begin{equation}
s_k^R=s_{k-1}^Re_k^R,\qquad s_0^R=\epsilon,
\label{eq:recovery-prefix-update}
\end{equation}
where $\epsilon$ is the empty string. The projected state advances to $x_k^R$. Rejected candidates return feedback for revision.

Synthesis continues until the~\gls{cca} confirms that the recovery string is nonblocking. The completed outline specifies task-level recovery behavior. These events still require executable primitive sequences and a safety monitor covering interactions with normal tasks and recovery tasks. The outline is therefore passed to the \glspl{ra} for primitive composition and then to the \gls{cca} for safety synthesis. \jltwo{This handoff forms the third section of~\Cref{fig:recovery-outline}, and the two procedures are detailed in~\Cref{subsec:primitive_composition,subsec:safety-monitoring}, respectively.}

\subsubsection{Feasibility Validation}
\label{subsubsec:feasibility-validation}

\begin{algorithm}[t]
\caption{Capability-Based Feasibility Validation}
\label{alg:feasibility_validation}
\begin{algorithmic}[1]
\algrenewcommand\algorithmicindent{1em}
\footnotesize
\Procedure{FeasibilityValidation}
{$\mathcal{P}_i,v_i,v_i'$}
    \Statex \textit{Backward derivation}
    \State $\mathcal{P}_{i,k}^{R} \gets \emptyset$
    \For{$\rho \in \mathcal{P}_i$}
        \If{$v_i' \in \hat{V}'_{\rho}$}
            \State $\mathcal{P}^{R}_{i,k} \gets \mathcal{P}^{R}_{i,k} \cup \{\rho\}$
        \EndIf
    \EndFor
    \If{$\mathcal{P}_{i,k}^{R}=\emptyset$}
        \State \Return $\mathrm{false}$
    \EndIf

    \Statex \textit{Forward validation}

    \State $\mathcal{P}^{R}_{i,k} \gets \{\rho\in\mathcal{P}^{R}_{i,k} \mid
        \exists\,\boldsymbol{\theta}_{\rho}\in\Theta_{i,\rho}:
        C_{\rho}(v_i,v_i',\boldsymbol{\theta}_{\rho})=1\}$
    \If{$\mathcal{P}_{i,k}^{R}=\emptyset$}
        \State \Return $\mathrm{false}$
    \EndIf

    \State \Return $(\mathrm{true},\mathcal{P}_{i,k}^{R})$
    
\EndProcedure
\end{algorithmic}
\end{algorithm}

Each candidate recovery event must be supported by the assigned resource’s capabilities before it can extend the recovery outline. Therefore, feasibility validation checks whether the assigned resource can support a proposed recovery event under the projected recovery conditions.~\Cref{alg:feasibility_validation} combines backward derivation of required primitives with forward validation of their execution constraints\jltwo{, which form the feasibility validation of the \gls{ra} in the second section of~\Cref{fig:recovery-outline}}. The algorithm is applied to each change of $v_i$, and $\mathcal{P}^{R}_{i,k}$ combines the returned sets. Backward derivation identifies the primitives of $\mathcal{P}_i$ whose effects produce a condition in $v_i'$. For candidate recovery event $e_k^R$, these primitives are collected in $\mathcal{P}^{R}_{i,k}\subseteq\mathcal{P}_i$. \jl{The backward derivation step} identifies primitives for the intended recovery outcome without requiring the proposed recovery transition itself to be predefined. Identifying primitive support does not ensure that the corresponding capabilities are usable. Forward validation therefore requires
\vspace{-0.3\baselineskip}
\begin{equation}
\exists\rho\in\mathcal{P}_{i,k}^{R},\quad
\exists\boldsymbol{\theta}_{\rho}\in\Theta_{i,\rho}:
C_{\rho}(v_i,v_i',\boldsymbol{\theta}_{\rho})=1,
\label{eq:recovery-forward-feasibility}
\end{equation}
where $C_\rho$ is the function defined in~\Cref{subsubsec:recovery-requirements}. The candidate is rejected when no primitive in $\mathcal{P}^{R}_{i,k}$ has a satisfying parameter assignment. This check identifies whether the candidate event is supported. A rejection is symbolic when an intended condition is unsupported or when $v_i$ violates the preconditions $\hat{V}_\rho$. An intended condition is unsupported when no primitive of $r_i$ supports $v_i'$ or no transition of $G_j$ supports $v_j'$. For example, symbolic rejections include a machine $r_i$ asked to load a part, where no primitive supports $v_i'$; a robot $r_i$ placing a part into a machine $r_j$ already holding one, where no transition of $G_j$ supports $v_j'$; and a robot $r_i$ picking with a failed gripper, where $v_i$ violates $\hat{V}_\rho$. A rejection is physical when no $\boldsymbol{\theta}_\rho$ satisfies the execution constraints $\hat{\Theta}_{i,\rho}(v_i,v_i')$. For example, a robot $r_i$ picking a part outside the reach of $r_i$ is a physical rejection, where no $\boldsymbol{\theta}_\rho$ satisfies $\hat{\Theta}_{i,\rho}(v_i,v_i')$.

\begin{figure}[pos=t]
\smallskip
\smallskip
    \captionsetup{belowskip=-1pt}
    \includegraphics[width=.48\textwidth]{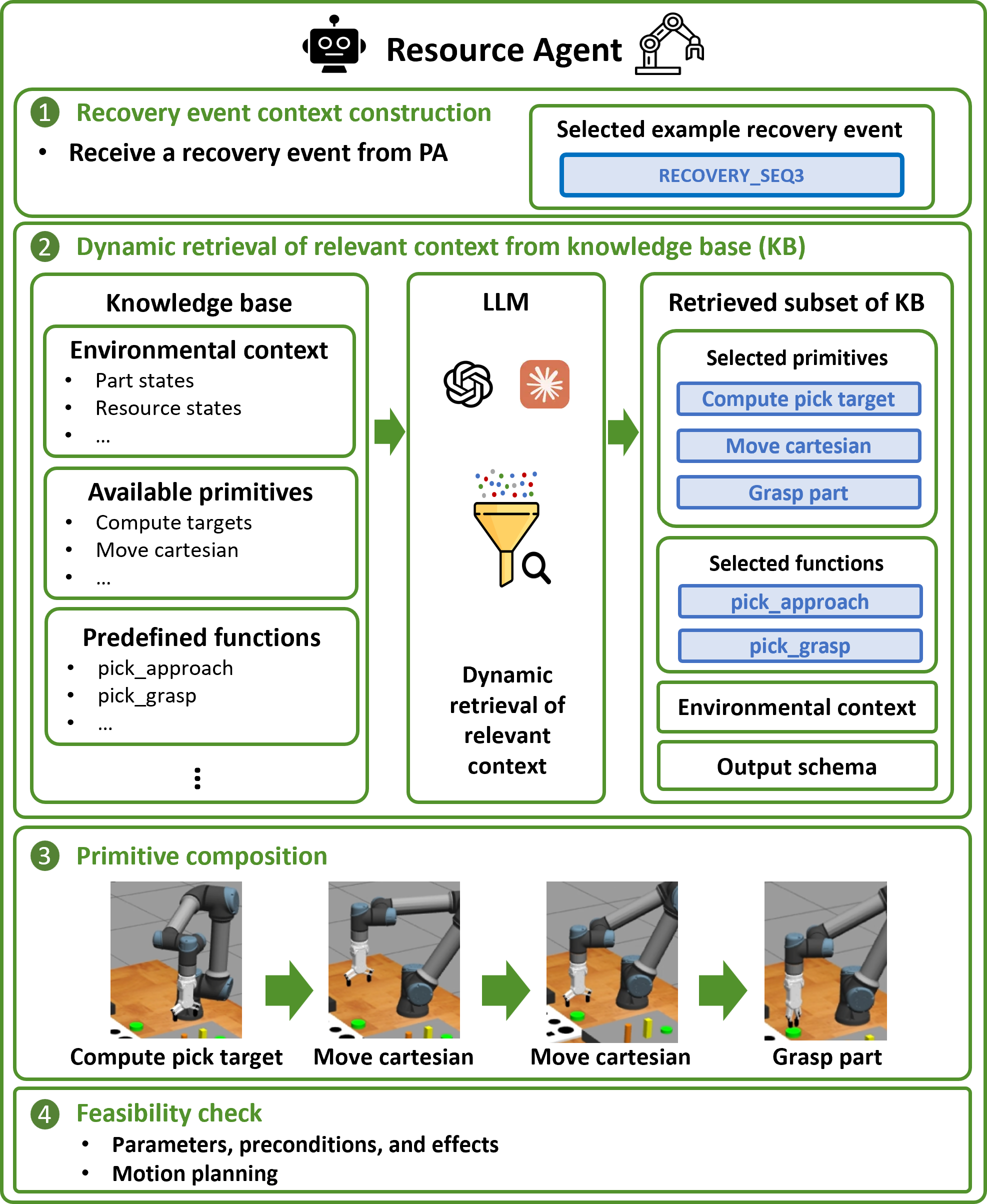}
    \caption{Primitive composition for recovery events. (1) The~\gls{ra} constructs the context for
the recovery event received from the~\gls{pa}. (2) The~\gls{llm} retrieves relevant information, primitives, and functions from the knowledge base $\mathcal{K}$. (3) The retrieved information supports construction of
the primitive composition $\mathit{PC}_k$. (4) The~\gls{ra} checks the resulting programs.}
    \label{fig:primitive-composition}
        \vspace{-20pt}
\end{figure}

\subsubsection{Safety Validation}
\label{subsubsec:safety-validation}

While recovery task synthesis generates actions to restore a path to task completion, these actions can introduce unsafe interactions with normal tasks and other recovery tasks. For example, a proposed recovery event can lead the system to an unsafe state by violating mutual-exclusion requirements or precedence constraints. The~\gls{cca} therefore evaluates each proposed event against the LTL$_f$ specifications in $\Phi$ using their corresponding~\gls{dfa} $\mathcal{A}_{\varphi}$. \jltwo{This evaluation and the nonblocking check are the safety validation of the \gls{cca} in the second section of~\Cref{fig:recovery-outline}.}

For each candidate $e_k^R$, the~\gls{cca} evaluates the proposed effects using the projected resource and product conditions. The projected successor $x_k^R$ incorporates the candidate's effects. The \gls{cca} deterministically evaluates $\ell(x_k^R)$ from these conditions, extending the proposition trace as
\vspace{-0.3\baselineskip}
\begin{equation}
\pi(s_Fs_{k-1}^Re_k^R)
=
\pi(s_Fs_{k-1}^R)\,\ell(x_k^R).
\label{eq:recovery-safety-trace-update}
\end{equation}

The resulting label advances each applicable~\gls{dfa} monitor from the state reached after processing $\pi(s_Fs_{k-1}^R)$. The~\gls{cca} checks whether an accepting state remains reachable from each updated monitor state. If this condition fails for any applicable specification, the candidate is rejected. For rejected candidates, the~\gls{cca} returns the corresponding requirement and projected conditions as feedback for revision. At the end of the recovery string, the~\gls{cca} checks the nonblocking condition in Eq.~\ref{eq:recovery_completion}. A string ending in a blocking state is rejected, and the~\gls{cca} returns the tasks that cannot be completed as feedback.

\subsection{Primitive Composition}
\label{subsec:primitive_composition}

Primitive composition translates validated recovery events into executable routines for the assigned resources. Primitives specify local execution conditions and effects but do not encode the task-specific dependencies needed to achieve a recovery outcome. The~\gls{ra} can use an~\gls{llm} to determine primitive ordering and parameter assignments from the recovery context~\cite{liang2023code,singh2023progprompt}. 

\jltwo{As depicted in the first section of~\Cref{fig:primitive-composition}, the~\gls{ra} constructs the context for each $e_k^R$ using its start condition $v_i$, intended end condition $v_i'$, and relevant product information. In the second section, the~\gls{llm} dynamically retrieves the relevant part and resource states, primitives, and predefined function decompositions from $\mathcal{K}$ through lookups.} Using this information, the~\gls{ra} constructs $\mathit{PC}_k$ by selecting and ordering primitives from $\mathcal{P}_i$ and grounding their parameters. The third section shows the result of primitive composition.

The~\gls{ra} then checks the generated composition's structure, parameter bindings, and declared primitives against the projected resource conditions. The~\gls{ra} also checks through motion planning whether each program can be carried out. \jltwo{These are the two checks of the fourth section of~\Cref{fig:primitive-composition}.} The composition is required to achieve the intended condition according to Eq.~\ref{eq:recovery_sequence_feasibility}. A refused composition returns to the~\gls{llm} with the finding for revision. The resulting program thus provides the executable behavior needed for recovery.

\subsection{Safety Monitoring}
\label{subsec:safety-monitoring}

Primitive composition specifies how each recovery event is executed by its assigned resource. Although the resulting composed program may achieve the intended recovery state, its motion and intermediate state changes can introduce unsafe interactions with normal tasks and other recovery tasks. Therefore, the~\gls{cca} monitors the projected recovery behavior with the safety specifications. This process consists of constructing the safety monitor and parallel composition for safety monitoring, as illustrated in~\Cref{fig:safety-monitor}.

\subsubsection{Safety Monitor Construction}
\label{subsubsec:safety-monitor-construction}

Recovery events introduce behavior beyond the predefined plant $G$. To monitor this behavior, the~\gls{cca} determines how the conditions produced by the generated primitive compositions affect the active safety specifications $\Phi$. These conditions can include changes in resource occupancy, product states, and other $AP$s relevant to interactions with ongoing tasks. Safety monitor construction for recovery events therefore connects the projected behavior of $\mathit{PC}_k$ to the specification automata $\mathcal{A}_{\varphi}$. This connection allows newly introduced recovery behavior to be monitored.

\begin{figure}[pos=t]
\smallskip
\smallskip
    \captionsetup{belowskip=-1pt}
    \includegraphics[width=.48\textwidth]{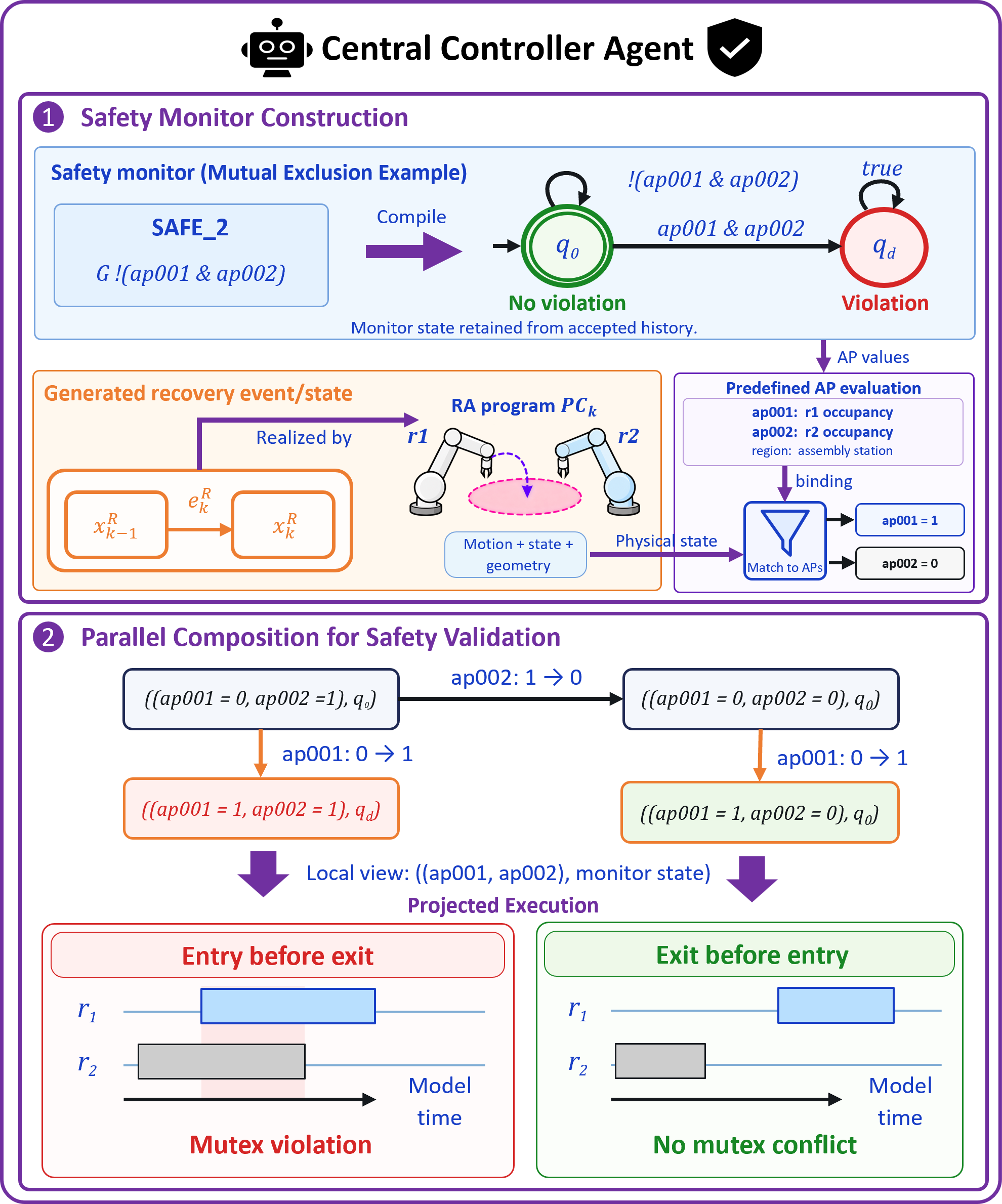}
    \caption{Safety monitoring of generated recovery behaviors. (1) Safety specifications are compiled into
monitors, while predefined $AP$s connect the projected primitive behaviors to the monitored conditions. (2) Parallel composition evaluates interactions among recovery and normal tasks.}
    \label{fig:safety-monitor}
        \vspace{-20pt}
\end{figure}

To apply the existing safety specifications to a generated recovery event, the~\gls{cca} uses physical evidence provided by the~\gls{ra}. The~\gls{cca} relates the conditions described by this evidence to predefined atomic propositions. This establishes the connection between the recovery event's behavior and the safety automata $\mathcal{A}_{\varphi}$. The automata use the~\gls{dfa} representation introduced in~\Cref{subsubsec:recovery-requirements}. \jltwo{For example, the first section of~\Cref{fig:safety-monitor} illustrates the mutual-exclusion requirement \texttt{SAFE\_2}.} The proposition \texttt{ap001} represents occupancy of the assembly station by $r_1$. The proposition \texttt{ap002} represents occupancy by $r_2$. The assembly station region is defined by numerical bounds. The physical evidence includes motion trajectories and the geometry of robot components and carried parts. The resource model projects their occupied space in the same coordinate frame as the region. The~\gls{cca} uses these projections to relate each recovery event's modeled behavior to the predefined atomic propositions.

\subsubsection{Parallel Composition for Safety Monitoring}
\label{subsubsec:parallel-composition}

Recovery events can use the same resources as ongoing tasks or depend on conditions established by other tasks. Verification cost increases with the joint state space~\cite{lim2026logic}. To reduce the search, the~\gls{cca} builds a local parallel composition~\jl{(\Cref{defn:parallel-composition})} from the current system state. The local model covers the proposed recovery alternatives, the remaining steps of running tasks, and the modeled steps needed for completion. The resources and products involved in these steps are included to account for their interactions. The composition pairs plant states with monitor states. Each monitor starts from the state reached after processing the execution history through the fault, $s_F$. The~\gls{cca} then advances the monitor from the previously accepted recovery prefix $s_{k-1}^R$. For each new projected transition, the~\gls{cca} evaluates the predefined $AP$s and checks whether the monitor reaches a violation state.

For example, \texttt{SAFE\_2} specifies $\mathbf{G}\neg(\texttt{ap001}\wedge\texttt{ap002})$.
The second section of~\Cref{fig:safety-monitor} shows $r_2$ initially occupying the assembly station. Entry by $r_1$ before $r_2$ exits would make both propositions true and reach the violation state $q_d$. The~\gls{cca} therefore blocks the start of the recovery event causing this entry. When $r_2$ exits before $r_1$ enters, the robots do not occupy the assembly station simultaneously. This ordering satisfies \texttt{SAFE\_2}. The~\gls{cca} allows the start later when safety checks pass.

\subsubsection{Illustrative Recovery Example}
\label{subsubsec:recovery-example}

\begin{figure*}[t]
\smallskip
\smallskip
    \centering
    \includegraphics[width=.95\textwidth]{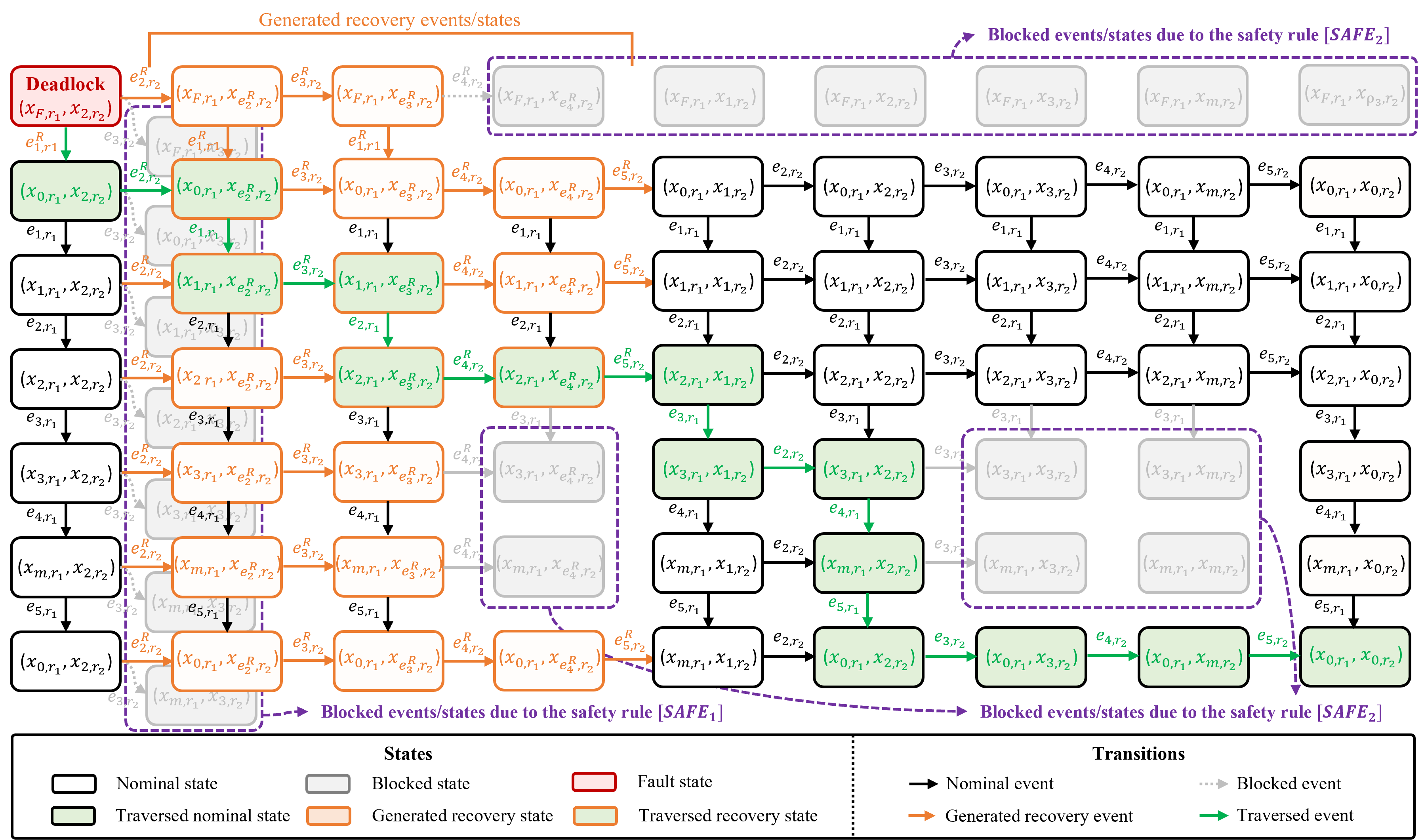}
    \caption{Joint behavior of $r_1$ and $r_2$, incorporating generated recovery events and states of an assembly station. Recovery begins from the post-fault deadlock $(x_{F,r_1},x_{2,r_2})$. Orange borders and arrows are generated recovery states and events. Green boxes lead to a safe sequence combining recovery and nominal events to resume task execution. Gray states and transitions indicate behaviors blocked by safety rules $\mathit{SAFE}_1$ and $\mathit{SAFE}_2$.}
    \label{fig:recovery-example}
    \vspace{-15pt}    
\end{figure*}

The recovery example illustrated in~\Cref{fig:recovery-example} demonstrates how the proposed framework resolves the deadlock introduced in~\Cref{subsubsec:failure-example} for the two-robot assembly station. In the post-fault state $x_F=(x_{F,r_1},x_{2,r_2})$, the nominal model provides no transition for robot $r_1$ to continue its task. $\mathit{SAFE}_1$ also blocks $r_2$ from placing $P_2$ because the placement of $P_1$ remains incomplete. The fault detection initiates the recovery workflow in~\Cref{fig:workflow}(b).

Following the recovery task synthesis in~\Cref{fig:recovery-outline}, the~\gls{pa} generates recovery events using the observed conditions, remaining requirements, and available capabilities in $\mathcal{K}$. Event $e_{1,r_1}^{R}$ returns $r_1$ to $x_{0,r_1}$, while events $e_{2,r_2}^{R},\ldots,e_{5,r_2}^{R}$ connect $r_2$ through additional recovery states to $x_{1,r_2}$. Each candidate extends the accepted recovery prefix only after passing the~\gls{ra}'s feasibility checks and the~\gls{cca}'s safety checks. The~\gls{ra} then constructs primitive compositions for the accepted recovery events, following \Cref{fig:primitive-composition}. As shown in~\Cref{fig:safety-monitor}, the~\gls{cca} maps their projected behavior to predefined atomic propositions and evaluates interactions with nominal tasks. For example, $\mathit{SAFE}_2$ blocks $e_{3,r_1}$ at $(x_{2,r_1},x_{e_4^{R},r_2})$ because $r_2$ occupies the shared assembly area. After $e_{5,r_2}^{R}$ moves $r_2$ to $x_{1,r_2}$, $r_1$ can enter the area. The green path in~\Cref{fig:recovery-example} shows a safe sequence combining recovery and nominal events. Robot $r_1$ completes its placement and returns to $x_{0,r_1}$ before $r_2$ places $P_2$. Although $(x_{0,r_1},x_{2,r_2})$ also occurs earlier in the path, the monitor states record that $P_1$ has been placed, allowing $r_2$ to proceed.

%% file: 60_casestudy.tex
The case studies evaluate whether the proposed neuro-symbolic framework can generate recovery behavior beyond what the predefined plant model allows. The evaluation covers recovery task synthesis and primitive composition. We assess the feasibility and safety of the generated recovery behaviors. We also evaluate whether they enable the continuation of remaining tasks.

\subsection{Case Study Setup}
\label{subsec:casestudy-setup}

\input{tables/table2-resource-primitives}

\begin{figure*}[t]
\smallskip
\smallskip
    \centering
    \includegraphics[width=.98\textwidth]{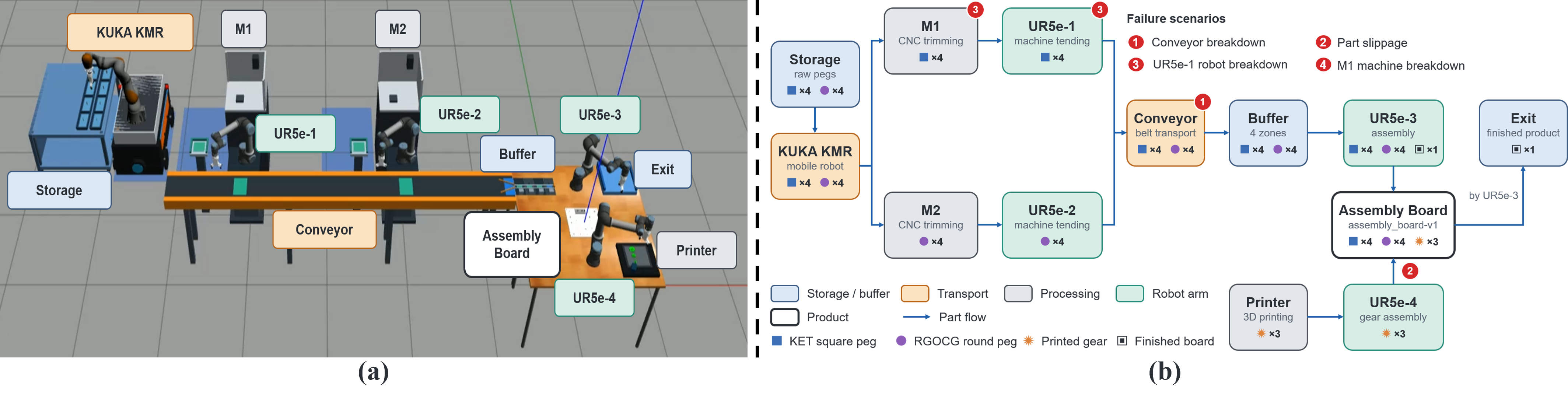}
    \caption{Manufacturing cell and nominal workflow used in the case studies. (a) Cell layout and resource locations. (b) Product flow for assembling an assembly board from four square pegs, four round pegs, and three printed gears. Numbered markers indicate the four failure scenarios: (1) conveyor breakdown, (2) part slippage, (3) UR5e-1 breakdown, and (4) M1 machine breakdown.}
    \label{fig:casestudy-setup}
    \vspace{-15pt}  
\end{figure*}

\Cref{fig:casestudy-setup}(a) shows the manufacturing cell and the nominal workflow. This cell is designed as a simulation testbed in Gazebo for recovery evaluation~\cite{koenig2004design}. This cell includes transport, machining, and assembly. This setup tests whether the framework can synthesize recovery across heterogeneous resources and various tasks. For transport, we use a KUKA KMR iiwa mobile manipulator~\cite{kukaKMR} and a simulated belt conveyor. Four UR5e robots~\cite{ur5e} are designated UR5e-1 through UR5e-4. M1 and M2 are simplified CNC stations. The cell also includes Storage, a four-zone buffer, a simplified printer, and Exit. The assembly task uses selected components from NIST Assembly Task Board 1~\cite{kimble2020benchmarking}. The target Assembly Board contains four square pegs, four round pegs, and three preprinted gears. 

\Cref{fig:casestudy-setup}(b) shows the nominal product flow. KMR delivers raw materials to M1 and M2 for machining
into square and round pegs, respectively. Robots UR5e-1 and UR5e-2 unload the
processed pegs onto the Conveyor. The conveyor transfers them to the Buffer. Robot UR5e-3 retrieves the pegs from the Buffer and assembles them into the assembly board. Robot UR5e-4 retrieves the printed gears
from the printer and assembles them into the same board.
Once the assembly process is finished, UR5e-3 transfers the assembled product to the exit station.

As discussed in ~\Cref{subsubsec:execution-primitives}, the available primitives of each resource form the set $\mathcal{P}_i$. \Cref{tab:resource-primitives} lists these execution primitives for the manufacturing cell. They were selected to support transport, machining, and assembly through reusable resource operations. Predefined compositions realize the nominal task events in the plant model. During recovery, the~\glspl{ra} bind parameters and order these primitives to realize generated recovery events. Each composition $\mathit{PC}_k$ must transform the current condition $v_i$ into the required successor condition $v_i'$ while satisfying the resource execution constraints.

Following the safety requirements introduced in~\Cref{subsubsec:recovery-requirements}, \Cref{tab:safety-specifications} summarizes the LTL$_f$ specifications $\Phi$ used in the manufacturing cell. Each atomic proposition $a_i$ describes a resource occupying an area, a part entering an area, or a part completing a process. These specifications were selected to capture the physical access restrictions and precedence relationships that must remain when recovery events are generated outside the nominal workflow. Generated recovery events are checked through~\gls{cca} against these specifications. Specifically, they enforce mutual exclusion in the assembly board area $B$, the combined access and workholding areas of each machining station, M1 and M2. They also enforce precedence relationships among the parts during trimming and assembly. 

\input{tables/table3-safety-specifications}

\subsection{Failure Scenarios and Recovery Behaviors}
\label{subsec:failure-scenarios}

\begin{figure}[pos=t]
\smallskip
\smallskip
    \captionsetup{belowskip=-1pt}
    \includegraphics[width=.48\textwidth]{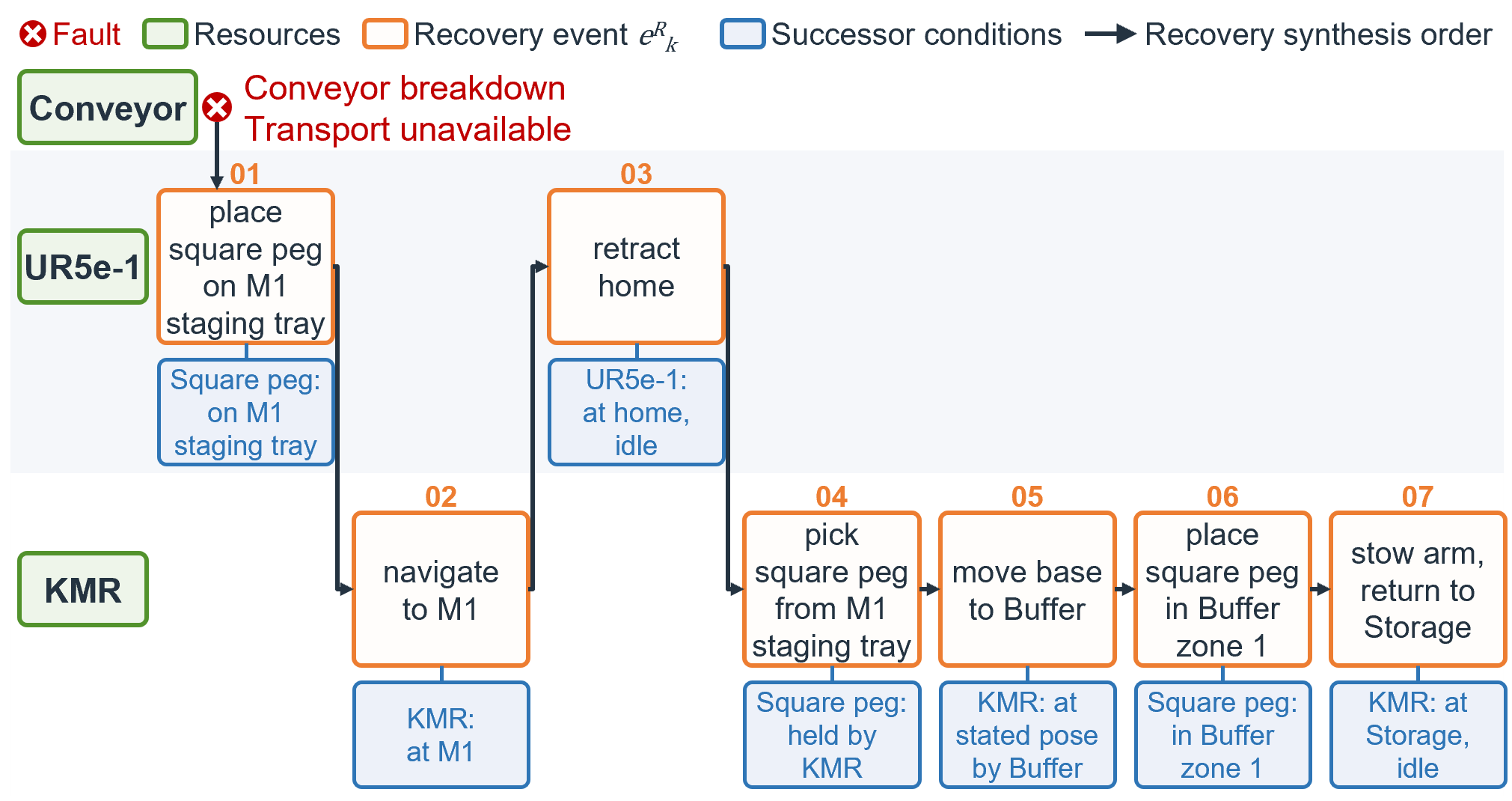}
    \caption{Recovery outline for the conveyor breakdown scenario. Recovery events appear in the lanes of their assigned resources, with blue boxes showing successor conditions. Numbering and solid arrows indicate recovery synthesis order.}
    \label{fig:recovery-behaviors}
        \vspace{-20pt}
\end{figure}

The four failure scenarios interrupt different parts and resources of the nominal workflow shown in~\Cref{fig:casestudy-setup}. 
\jl{All four are unexpected faults that the system has not seen before (\Cref{subsubsec:unexpected-faults}), under the assumptions in~\Cref{subsubsec:problem-statement}. The nominal behavior of the system does not provide a path to task completion from its post-fault state.}
The selected prompt inputs and outputs for recovery task synthesis and primitive composition are presented in Appendix~A and Appendix~B of the supplementary material, respectively, using the part slippage scenario. \Cref{fig:recovery-behaviors} shows the recovery outline selected from the proposed framework for the conveyor breakdown scenario. Appendix~C lists the outlines for all four scenarios. For each scenario, we identify the failure point and explain why the nominal workflow cannot continue. We then describe how the available capabilities and recovery requirements guide the recovery.

\paragraph{\textbf{Conveyor Breakdown}}
After picking the finished square peg from M1, UR5e-1 cannot complete its transfer because the conveyor stops before the peg is released. \jltwo{In~\Cref{fig:recovery-behaviors}, the KUKA KMR provides an alternative transport between the machining and assembly areas.} The M1 staging tray supports the handoff by allowing UR5e-1 to release the peg. $\varphi_2$ requires UR5e-1 to retract to home before the KMR picks the peg. Delivering pegs to the buffer is not part of the KMR's nominal model. Therefore, the framework proposes a KMR base pose near the buffer for this new delivery task. The recovery reconnects the peg to the remaining nominal workflow.

\paragraph{\textbf{Part Slippage}}
The small gear slips from UR5e-4 while being lowered toward its assembly target. $\varphi_5$ requires the small gear to complete assembly before the 4\,mm square peg. Since the slipped gear blocks the next task, the process results in a deadlock state. The gear lies outside UR5e-4's reach but is reachable by UR5e-3. \jltwo{The framework therefore reassigns gear recovery to UR5e-3.} Since UR5e-3 already holds the 4\,mm square peg, it temporarily places the peg in the buffer. $\varphi_1$ requires UR5e-4 to retract back to home pose and clear the board area. UR5e-3 then retrieves the gear and completes the assembly. Retrieving the square peg from the buffer restores the nominal assembly task.

\paragraph{\textbf{Robot Breakdown}}
UR5e-1's gripper fails after the robot reaches into M1 but before it grasps the square peg. The peg still remains in M1, while the robot's arm is operational. $\varphi_2$ requires the robot to clear M1's areas before another resource can enter. \jltwo{The recovery therefore uses the robot's remaining movement capability to retract to home pose.} The framework then assigns the KMR to retrieve the square peg from M1 and deliver it to the conveyor in place of UR5e-1. This alternative assignment reconnects the square peg to the nominal workflow.

\paragraph{\textbf{Machine Breakdown}}
Machine M1 fails while trimming the square peg when machine M2 is still processing the round peg. $\varphi_7$ requires the square trim to finish before the round trim. \jltwo{The recovery therefore pauses M2's round-peg job.} UR5e-2 then temporarily unloads the round peg to the M2 staging tray. $\varphi_4$ requires the square peg to complete its trim before entering the board area, so its remaining processing cannot be skipped. The framework uses M2's available square program and assigns the KMR to carry the square peg from M1 to M2. During the part exchange, access to M2 must remain under $\varphi_3$. After M2 completes the square trim, UR5e-2 transfers the square peg to the conveyor and reloads the round peg to resume its program. This sequence preserves the required trim order while satisfying the mutual exclusion requirement.

\subsection{Evaluation and Analysis}
\label{subsec:evaluation-analysis}

\input{tables/table4-experimental-setup}

\begin{figure*}[t]
\smallskip
\smallskip
    \centering
    \includegraphics[width=.98\textwidth]{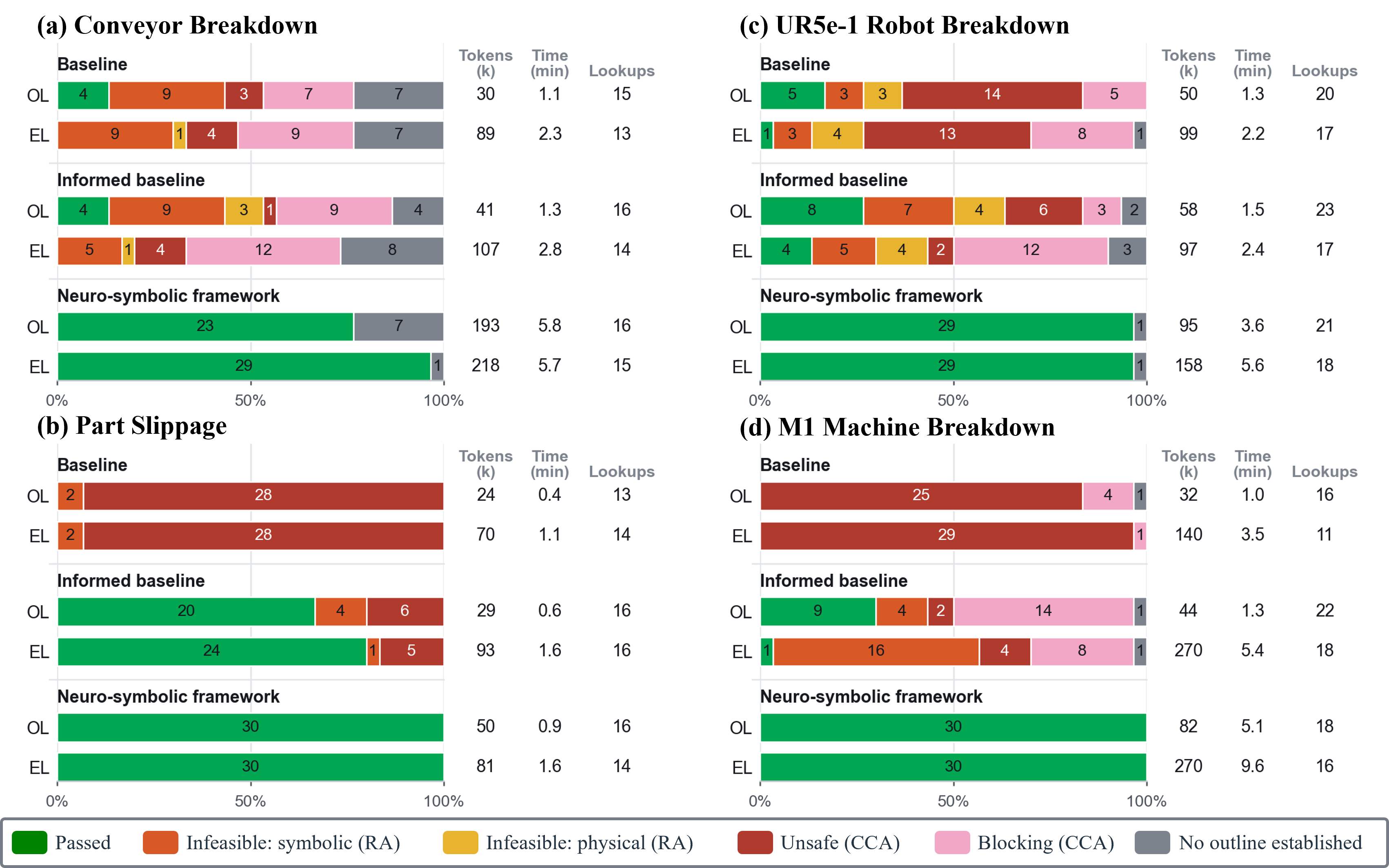}
    \caption{Outcome of each attempt by method and failure scenario: (a) Conveyor breakdown, (b) Part slippage, (c) UR5e-1 robot breakdown, (d) M1 machine breakdown. Each bar shows 30 attempts (three~\glspl{llm} × 10 runs). Only the framework is checked during generation; after generation, every outline is checked with~\gls{ra} and~\gls{cca}. The median tokens, time and lookups per attempt are shown on the right.}
    \label{fig:performance-results}
    \vspace{-15pt}   
\end{figure*}

The evaluation examines the manufacturing cell and safety specifications described in~\Cref{subsec:casestudy-setup} and the failure scenarios illustrated in~\Cref{subsec:failure-scenarios}. We assess how consistently the generated recovery outlines satisfy the feasibility, safety, and task-completion requirements formulated in~\Cref{subsec:formulation}.

\Cref{tab:experimental-setup}(a) defines the three compared methods. The baseline establishes recovery-generation performance without supplied safety rules or validation. The informed baseline receives the safety rules in its prompt without validation. Comparing these two methods examines whether supplying the safety requirements alone improves recovery generation. The proposed neuro-symbolic framework follows the generation and validation process using~\gls{ra} and~\gls{cca} described in~\Cref{sec:recovery}. The safety rules are omitted from its generation prompt to examine whether symbolic validation and feedback can guide recovery generation and block unsafe behaviors without supplying these requirements to the~\gls{llm}. 

The generation levels in~\Cref{tab:experimental-setup}(b) compare~\gls{ol} generation, which proposes the whole outline at once, and~\gls{el} generation, which proposes one event per turn. This comparison evaluates whether coordinating the complete sequence in one proposal or generating events through repeated interactions produces more reliable recovery. We compare success rates, elapsed time, total input and output tokens, and lookups to assess these settings. Applying the same scenarios, specifications, and 40-turn limit keeps the experimental conditions comparable across methods and generation levels. Claude Opus 5.5, GPT-6.1 Sol, and GPT-6.1 Terra (medium reasoning effort) provide three model choices for examining whether the observed differences between methods remain consistent across~\glspl{llm}.

\Cref{tab:experimental-setup}(c) defines the primitive composition stage. For each scenario and each~\gls{llm}, we selected the three passed event-level framework outlines with the fewest events. In total, we selected 36 outlines, nine per scenario and twelve per~\gls{llm}. The~\gls{llm} that generated each outline also performed its primitive composition. Each event's~\gls{ra} checks its program against the primitives' declared effects and by motion planning in the cell recorded at the failure. We report the compositions passed, the programs refused, lookups, elapsed time, and tokens.

\subsubsection{Recovery Task Synthesis Results}

As formulated in~\Cref{subsec:formulation}, a recovery task must restore a path from the post-fault state to a state where nominal events can complete the remaining tasks. Each recovery event is therefore checked for safety and feasibility requirements, defined in~\Cref{subsubsec:recovery-requirements}.~\Cref{fig:performance-results} reports the outcome of the 720 recovery task synthesis attempts, grouped by method within each failure scenario. An attempt passed when its task outline satisfied all requirements. Recovery task outlines that failed a check were labeled by the first failed check: \emph{infeasible: symbolic} or \emph{infeasible: physical} (\gls{ra}), and \emph{unsafe} or \emph{blocking} (\gls{cca}). The symbolic and physical labels correspond to the rejections defined in~\Cref{subsubsec:feasibility-validation}, and the unsafe and blocking labels to the~\gls{cca}'s safety and nonblocking checks in~\Cref{subsubsec:safety-validation}. Blocking indicates that every event is safe and feasible, but the remaining tasks cannot be completed. \emph{No outline established} covers attempts that did not converge to a complete recovery task outline.

Under these criteria, the baseline passed only 10 of 240 attempts (4\%). The baseline produced unsafe outlines in 144 attempts (60\%). A further 36 attempts (15\%) were infeasible, and 34 (14\%) were blocking. These results show what the~\gls{llm} proposes when it neither knows the safety specifications nor receives feedback. Most of its outlines cannot be executed safely. Providing the safety specifications in the prompt increased the pass rate of the informed baseline to 70 of 240 attempts (29\%) and reduced unsafe outcomes to 30 attempts (12.5\%). However, the specifications did not guarantee safety. All 30 remaining unsafe outlines still violated the mutual exclusion constraints. Beyond safety, feasibility and task completion remained issues, with 63 attempts (26\%) infeasible and 58 (24\%) blocking. Although most of the needed information was in~$\mathcal{K}$, the~\gls{llm} often failed to derive a feasible outline that reconnected to the remaining tasks. Physical constraints also caused 12 of the informed baseline's failures. In each, a proposed motion would collide with a station. Thus, unlike the stated safety rules, feasibility often has to be inferred or calculated from the facts. The neuro-symbolic framework addressed these challenges by using validation feedback to guide revisions during synthesis. As described in~\Cref{subsec:task-synthesis}, the~\gls{ra} evaluated whether the assigned resources could support the proposed events, while the~\gls{cca} checked safety and task continuation. When a proposal failed, the checks returned the violation details and conditions, allowing the~\gls{llm} to revise the proposed events. With this generation and validation process, the framework produced passing outlines in 230 of 240 attempts (95.8\%). The remaining ten attempts ended without a complete recovery task outline. Although the~\glspl{ra} provided feedback on refused proposals (e.g., KMR motions that failed feasibility validation), the~\gls{llm} could not propose an acceptable event that passed all checks. These outcomes illustrate the framework's limitation depending on the~\gls{llm}'s reasoning capability to use feedback to find an alternative recovery. Despite occasional failures to converge, the framework improved its effectiveness in generating passing recovery task outlines while consistently blocking proposals that failed validations.

\input{tables/table5-primitive-composition-results}

The effect of generation level varied across methods. Moving from~\gls{ol} to~\gls{el} reduced the number of passing outlines from 9 to 1 for the baseline and from 41 to 29 for the informed baseline. For the neuro-symbolic framework, the count slightly increased from 112 to 118. Generating one event at a time therefore did not substantially improve the pass rate of any method. Generation at~\gls{el} required more effort across all three methods. Median token use increased from 30,000 to 90,000 for the baseline, 40,000 to 109,000 for the informed baseline, and from 78,000 to 176,000 for the framework. The corresponding generation times increased from 1.0 to 2.1 minutes, from 1.1 to 2.8 minutes, and from 3.6 to 5.6 minutes, respectively. Thus,~\gls{ol} is preferable in industrial settings where synthesis time and token use are crucial. The \gls{el} can be used when we let~\gls{llm} focus on one event at a time, at a greater cost of effort. This can help in scenarios where outlines at~\gls{ol} are refused repeatedly.

\begin{figure}
\smallskip
\smallskip
    \captionsetup{belowskip=-1pt}
    \includegraphics[width=.48\textwidth]{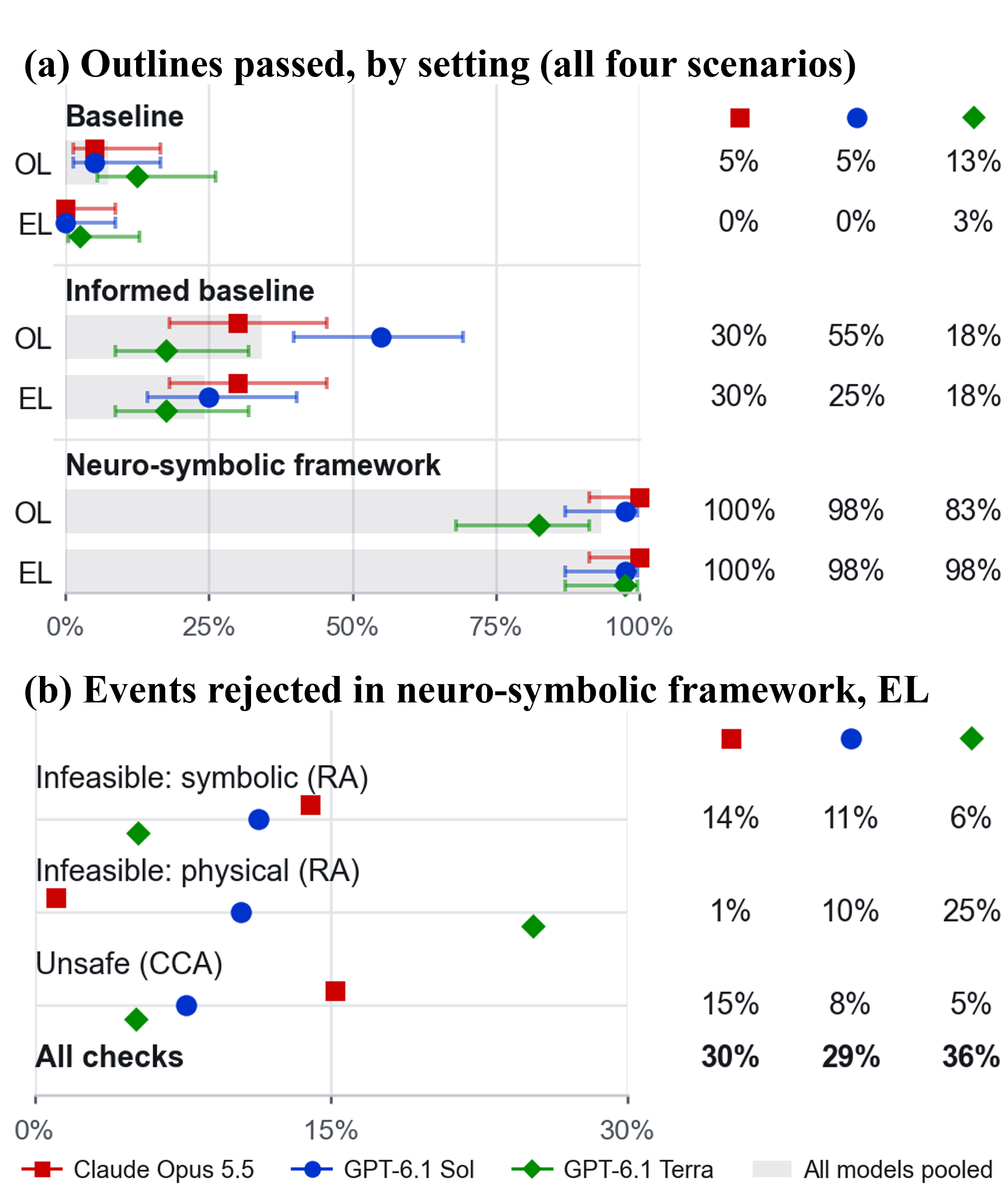}
    \caption{Comparison of the three~\glspl{llm}. (a) Share of attempts that passed, by method, across all four failure scenarios (40 attempts per marker), with 95\% confidence intervals. (b) Share of candidate events that each check rejected in the~\gls{el} neuro-symbolic framework.}
    \label{fig:model-comparison}
        \vspace{-20pt}
\end{figure}

The framework improved pass rates for all three~\glspl{llm} at both generation levels~(\Cref{fig:model-comparison}(a)). Claude Opus 5.5 passed all 40 attempts at each level, while GPT-6.1 Sol passed 39 of 40. GPT-6.1 Terra improved from 33 passing attempts at~\gls{ol} to 39 at~\gls{el}. All three~\glspl{llm} still proposed events that required correction. During~\gls{el} synthesis, the checks rejected 30\%, 29\%, and 36\% of candidate events proposed by Opus, Sol, and Terra, respectively (\Cref{fig:model-comparison}(b)). Physical feasibility checks rejected 25\% of Terra's proposed events, compared with 1\% for Opus and 10\% for Sol. Opus's rejections were mostly in safety and symbolic feasibility, at 15\% and 14\%, respectively. Although Opus achieved the highest pass rate, Terra's comparable performance at~\gls{el} suggests that lower-cost models can also generate reliable recovery task outlines when they are supported by validation and feedback.

\subsubsection{Primitive Composition Results}

Primitive composition was performed one recovery event at a time so that the assigned~\gls{ra} could validate each program before the next event (\Cref{subsec:primitive_composition}). We measured the percentage of outlines with all events successfully composed and the percentage of individual events with an accepted program across all outlines. As a result, the framework completed primitive composition for 28 of the 36 outlines (78\%) and for 85\% of all events~(\Cref{tab:primitive-composition}(a)).

Although longer recovery outlines contain more events, shorter outlines can still require more tokens and program revisions. During primitive composition, the framework carries recovery information including the assigned resource, the related nominal functions, and the available primitives as the~\gls{llm} develops and revises the program. Token use therefore can depend on how much relevant context each call carries. For example, \jl{during the part slippage scenario, the framework had fewer events per outline than the conveyor breakdown scenario} (a median of five versus eight). Both scenarios took a median of 23 LLM calls, \jl{but the part slippage scenario} used more tokens per call (18,525 versus 7,389 at the median) and had more refused programs per outline (a median of four versus zero). \jl{The part slippage scenario} thus used about three times as many tokens per outline (377,000 versus 135,000), despite fewer lookups (57 versus 62).

While the three models achieved similar pass rates in recovery task synthesis, there were larger differences in the percentage of outlines successfully composed during primitive composition. Claude Opus 5.5 and GPT-6.1 Sol each fully composed all 12 of their selected outlines, while GPT-6.1 Terra completed four of 12 (Table 5(b)). In recovery task synthesis at~\gls{el}, Terra passed 39 of 40 attempts, showing it could consistently propose a sequence that met the requirements. However, when primitive composition was carried out for every event in the selected outline, Terra completed only an average of 56\% of events per outline. Six of its eight incomplete compositions stopped at events outside the assigned resource’s nominal functions, where the model had to determine how to combine the available primitives for an unfamiliar task. Thus, these results suggest that models with stronger reasoning capabilities could be selected to compose new sequences of primitives when existing nominal functions offer limited guidance for a recovery event.

\subsubsection{Discussion and Limitations}

The recovery case studies demonstrated how the neuro-symbolic framework can restore a path to nominal production after an unexpected disruption. While safety specifications and information about the current environment can support the~\gls{pa} in choosing resources and proposing a sequence of recovery events, they do not guarantee that the resulting outline meets the requirements for safety, feasibility, and task continuation. Therefore, applying checks through the~\glspl{ra} and the~\gls{cca} not only filters out proposals that fail to meet the recovery requirements but also gives the~\gls{pa} specific feedback for generating context-aware revisions at runtime.

While the proposed framework was effective in proposing safe and feasible recovery options across the failure scenarios, the case studies revealed several limitations. One major limitation is planning time. Median synthesis times ranged from 3.6 to 5.6 minutes, and primitive composition took another 14.8 minutes per outline at the median. The framework is therefore best suited to disruptions that allow the cell to remain safely paused while a recovery is planned. Another limitation is that a recovery outline can include unnecessary transfers. In the conveyor breakdown scenario, for example, one outline had UR5e-1 pick up the square peg from M1 and place it back in M1 before picking it up again for transfer to the staging tray. These repeated pick and place operations added two safe and feasible events that were unnecessary for the transfer. Future work should aim to identify optimal recovery sequences that avoid unnecessary actions. \jl{Verification cost is a further limitation. While the local composition reduces the search, the search still grows with the number of parts and resources that are involved. The framework therefore targets only local recovery within a cell. Scaling the verification to larger systems is left to future work.} The scope of the evaluation also limits how broadly these findings can be applied. The safety monitoring of composed programs remains to be evaluated. The study covered several failure scenarios in a single Gazebo cell. To assess how well the framework works beyond this setting, we should test it in other manufacturing environments, including physical cells where sensor noise, calibration errors, and variations in contact conditions can affect recovery.

%% file: tables/table2-resource-primitives.tex
\begin{table}[t]
\centering
\footnotesize
\caption{Execution primitives available to resources in the case studies.}
\label{tab:resource-primitives}
\begin{tabular}{p{0.23\linewidth} p{0.66\linewidth}}
\toprule
\textbf{Resource} & \textbf{Primitives} \\
\midrule

\texttt{ur5e-1} to \texttt{ur5e-4} &
\texttt{detect\_parts},
\texttt{compute\_pick\_targets},
\texttt{compute\_place\_targets},
\texttt{move\_to\_named\_pose},
\texttt{move\_cartesian},
\texttt{move\_relative},
\texttt{grasp\_part},
\texttt{release\_part} \\

KMR &
\texttt{detect\_parts},
\texttt{compute\_pick\_targets},
\texttt{compute\_place\_targets},
\texttt{move\_to\_named\_pose},
\texttt{move\_cartesian},
\texttt{move\_relative},
\texttt{grasp\_part},
\texttt{release\_part},
\texttt{move\_base} \\

M1, M2 &
\texttt{select\_program},
\texttt{start\_job},
\texttt{pause\_job},
\texttt{resume\_job},
\texttt{stop\_job} \\

Conveyor, Buffer &
\texttt{detect\_parts},
\texttt{compute\_transport\_targets},
\texttt{move\_relative} \\

\bottomrule
\end{tabular}
\vspace{-15pt}
\end{table}

%% file: tables/table3-safety-specifications.tex
\begin{table}[t]
\centering
\footnotesize
\caption{Safety specifications $\Phi$ (Eq.~8) in the case studies.}
\label{tab:safety-specifications}
\scriptsize
\setlength{\tabcolsep}{3pt}
\begin{tabular}{@{}l p{0.45\linewidth} p{0.45\linewidth}@{}}
\toprule
\textbf{No.} & \textbf{LTL$_f$ formula} & \textbf{Description} \\
\midrule

$\varphi_1$ &
$\mathbf{G}\,\neg(a_1 \wedge a_2)$, where \newline
$a_1 = \texttt{any}(r, B)$, $a_2 = \texttt{any}(r', B)$ &
At most one resource occupies $B$. \\

$\varphi_2$ &
$\mathbf{G}\,\neg((a_1 \vee a_2 \vee a_3) \wedge (a_4 \vee a_5 \vee a_6))$, where \newline
$a_i = \texttt{any}(r, A_i)$, $a_{i+3} = \texttt{any}(r', A_i)$ &
At most one resource occupies M1's combined access and workholding areas $A_1$--$A_3$. \\

$\varphi_3$ &
$\mathbf{G}\,\neg((a_1 \vee a_2 \vee a_3) \wedge (a_4 \vee a_5 \vee a_6))$, where \newline
$a_i = \texttt{any}(r, A_i)$, $a_{i+3} = \texttt{any}(r', A_i)$ &
At most one resource occupies M2's combined access and workholding areas $A_1$--$A_3$. \\

$\varphi_4$ &
$(\neg a_1 \mathbin{\mathbf{U}} (a_2 \wedge \neg a_1)) \vee \mathbf{G}\,\neg a_1$, where \newline
$a_1 = \texttt{part\_region\_entry}(p, B)$ \newline
$a_2 = \texttt{processCompleted}(p, \texttt{trim}, v_p)$ &
Each peg $p$ enters $B$ only after its trim yields the required result $v_p$ (square or circle). \\

$\varphi_5$ &
$(\neg a_1 \mathbin{\mathbf{U}} (a_2 \wedge \neg a_1)) \vee \mathbf{G}\,\neg a_1$, where \newline
$a_1 = \texttt{processCompleted}(p, \texttt{assembly}, t_p)$ \newline
$a_2 = \texttt{processCompleted}(q, \texttt{assembly}, t_q)$ &
The 4\,mm square peg $p$ completes assembly only after the small gear $q$ completes assembly. \\

$\varphi_6$ &
$(\neg a_1 \mathbin{\mathbf{U}} (a_2 \wedge \neg a_1)) \vee \mathbf{G}\,\neg a_1$, where \newline
$a_1 = \texttt{processCompleted}(p, \texttt{assembly}, t_p)$ \newline
$a_2 = \texttt{processCompleted}(q, \texttt{assembly}, t_q)$ &
The 4\,mm round peg $p$ completes assembly only after the 4\,mm square peg $q$ completes assembly. \\

$\varphi_7$ &
$(\neg a_1 \mathbin{\mathbf{U}} (a_2 \wedge \neg a_1)) \vee \mathbf{G}\,\neg a_1$, where \newline
$a_1 = \texttt{processCompleted}(p, \texttt{trim}, \texttt{circle})$ \newline
$a_2 = \texttt{processCompleted}(q, \texttt{trim}, \texttt{square})$ &
The 4\,mm round peg $p$ finishes its trim only after the 4\,mm square peg $q$ finishes its trim. \\

\bottomrule
\end{tabular}
\vspace{-15pt}
\end{table}

%% file: tables/table4-experimental-setup.tex
\begin{table}[t]
\centering
\footnotesize
\caption{Experimental setup: (a) compared methods; (b) outline generation, where outline-level generation proposes the whole outline at once and event-level generation one event per turn; (c) primitive composition of passed event-level outlines, one event at a time.}
\label{tab:experimental-setup}
\scriptsize
\setlength{\tabcolsep}{3pt}

\begin{tabular}{@{}p{0.46\linewidth} p{0.24\linewidth} p{0.22\linewidth}@{}}
\multicolumn{3}{@{}l}{\textit{(a) Compared methods}} \\
\toprule
\textbf{Method} & \textbf{Safety rules} & \textbf{Validation} \\
\midrule
Baseline & Not given & None \\
Informed baseline & In the prompt & None \\
Neuro-symbolic framework (proposed) & Not given & RA and CCA \\
\bottomrule
\end{tabular}

\vspace{6pt}

\begin{tabular}{@{}p{0.26\linewidth} p{0.68\linewidth}@{}}
\multicolumn{2}{@{}l}{\textit{(b) Outline generation}} \\
\toprule
\textbf{Parameter} & \textbf{Value} \\
\midrule
Generation & Outline-level (OL) and event-level (EL) \\
Failure scenarios & Conveyor breakdown, Part slippage, UR5e-1 robot breakdown, M1 machine breakdown \\
Safety specifications & $\varphi_1$--$\varphi_7$ (Table~\ref{tab:safety-specifications}) \\
Outline LLMs & Claude Opus 5.5, GPT-6.1 Sol, GPT-6.1 Terra \\
Attempts & 10 per method, level and scenario, for each LLM \\
Maximum turns & 40 per attempt \\
\bottomrule
\end{tabular}

\vspace{6pt}

\begin{tabular}{@{}p{0.26\linewidth} p{0.68\linewidth}@{}}
\multicolumn{2}{@{}l}{\textit{(c) Primitive composition}} \\
\toprule
\textbf{Parameter} & \textbf{Value} \\
\midrule
Outlines composed & 3 event-level framework outlines per LLM and scenario \\
Composing LLMs & Claude Opus 5.5, GPT-6.1 Sol, GPT-6.1 Terra \\
Composition checks & Primitive effects and motion planning \\
Maximum turns & 80 per composition \\
\bottomrule
\end{tabular}

\end{table}

%% file: tables/table5-primitive-composition-results.tex
\begin{table*}[t]
\centering
\caption{Primitive composition of event-level framework outlines, the three with the fewest events per~\gls{llm} and scenario: (a) by failure scenario, across the three~\glspl{llm} (9 outlines per scenario); (b) by~\gls{llm}, across the four failure scenarios (12 outlines per~\gls{llm}); 36 in total.}
\label{tab:primitive-composition}
\footnotesize
\begin{tabular*}{\textwidth}{@{\extracolsep{\fill}}l rr rrrrr@{}}
\multicolumn{8}{@{}l}{\textit{(a) By failure scenario}} \\
\toprule
 & \multicolumn{2}{c}{\textbf{Composed (\%)}} & \multicolumn{5}{c}{\textbf{Median per outline}} \\
\cmidrule(lr){2-3} \cmidrule(l){4-8}
\textbf{Failure scenario} & \textbf{Outlines} & \textbf{Events} & \textbf{Events} & \textbf{Lookups} & \textbf{Refused} & \textbf{Tokens (k)} & \textbf{Time (min)} \\
\midrule
Conveyor breakdown & 89 & 98 & 8 & 62 & 0 & 135 & 11.4 \\
Part slippage & 78 & 84 & 5 & 57 & 4 & 377 & 12.9 \\
UR5e-1 robot breakdown & 67 & 77 & 6 & 56 & 1 & 171 & 14.1 \\
M1 machine breakdown & 78 & 81 & 16 & 138 & 4 & 446 & 40.1 \\
\midrule
All & 78 & 85 & 7 & 60 & 2 & 277 & 14.8 \\
\bottomrule
\addlinespace[8pt]
\multicolumn{8}{@{}l}{\textit{(b) By LLM}} \\
\toprule
 & \multicolumn{2}{c}{\textbf{Composed (\%)}} & \multicolumn{5}{c}{\textbf{Median per outline}} \\
\cmidrule(lr){2-3} \cmidrule(l){4-8}
\textbf{LLM (medium effort)} & \textbf{Outlines} & \textbf{Events} & \textbf{Events} & \textbf{Lookups} & \textbf{Refused} & \textbf{Tokens (k)} & \textbf{Time (min)} \\
\midrule
Claude Opus 5.5 & 100 & 100 & 7 & 58 & 2 & 176 & 13.2 \\
GPT-6.1 Sol & 100 & 100 & 7 & 61.5 & 1 & 296 & 15.2 \\
GPT-6.1 Terra & 33 & 56 & 7 & 61.5 & 2 & 445 & 15.9 \\
\midrule
All & 78 & 85 & 7 & 60 & 2 & 277 & 14.8 \\
\bottomrule
\end{tabular*}
\vspace{-10pt}
\end{table*}

%% file: 70_conclusion.tex
In this work, we proposed a neuro-symbolic multi-agent framework for identifying recovery actions beyond predefined process models~\textit{(RC1)}, and verifying that actions proposed at runtime satisfy the modeled recovery requirements~\textit{(RC2)}. This approach addresses a limitation of manufacturing systems that rely on predefined process models. When an unexpected disruption requires actions beyond those models, the framework can propose and validate new recovery events. The case studies demonstrated that the framework can synthesize safe and feasible recovery outlines that restore a path to nominal production when disruptions affect parts or manufacturing resources, including conveyors, robots, and machines. For selected outlines, the framework composed executable programs from the available execution primitives, and the resources executed those programs in the simulated cell.

For practical industrial deployment, future work will focus on reducing the time a cell remains idle after a disruption. For recurring failures, the framework could reuse a validated recovery program when its preconditions still hold and the required resources are available, avoiding the time needed to repeat synthesis and primitive composition. \jl{We will also investigate how to identify recovery sequences that avoid unnecessary actions during execution and how to scale the verification to larger systems.} We will evaluate these efforts across different physical manufacturing cell configurations. The tests will assess whether the generated programs can restore nominal production under varying environmental and operating conditions, including changes in sensing, calibration, and physical contact.